\PassOptionsToPackage{nameinlink}{cleveref}
\documentclass[11pt,a4paper]{article}

\usepackage[T1]{fontenc}
\usepackage{lmodern}
\usepackage[margin=1in]{geometry}
\usepackage{amsmath,amssymb,amsthm}
\usepackage[shortlabels]{enumitem}
\usepackage{graphicx,xcolor}
\usepackage{tikz}
\usetikzlibrary{arrows.meta,calc}
\usepackage{booktabs}
\usepackage{mathtools}
\usepackage[hidelinks]{hyperref}
\usepackage[capitalise,noabbrev]{cleveref}
\theoremstyle{plain}
\newtheorem{theorem}{Theorem}
\newtheorem{lemma}[theorem]{Lemma}
\newtheorem{proposition}[theorem]{Proposition}

\newtheorem{observation}[theorem]{Observation}
\theoremstyle{definition}
\newtheorem{definition}[theorem]{Definition}
\theoremstyle{remark}
\newtheorem{remark}[theorem]{Remark}

\newcommand{\R}{\mathbb{R}}

\newcommand{\conv}{\operatorname{conv}}
\newcommand{\depth}{\operatorname{depth}}
\newcommand{\tr}{\operatorname{tr}}
\newcommand{\eps}{\varepsilon}
\newcommand{\Ot}{\widetilde{O}}

\title{Centerpoints, Tverberg Partitions and Colorful Choices via Forster Decomposition\thanks{This paper was submitted to a conference on December 2, 2026.}}
\author{Kunal Dutta\\[2pt]
  {\small Faculty of Mathematics, Informatics and Mechanics,}\\
  {\small University of Warsaw, Poland}
  \and
  Soumik Dutta\\[2pt]
  {\small Faculty of Mathematics, Informatics and Mechanics,}\\
  {\small University of Warsaw, Poland}}
\date{}

\begin{document}
\maketitle

\begin{abstract}
A point has depth $k$ in a set of $n$ points in $\R^d$ if every closed halfspace
containing it contains at least $k$ of the points, and the centerpoint theorem
guarantees a point of depth $n/(d+1)$. For three decades, algorithms whose
running time is polynomial in the dimension guaranteed only depth of order
$n/d^2$. Recently Cherapanamjeri ~[FOCS 2024] gave a randomized approximation algorithm that achieves directional depth $n/(32d)$,
although up to an $\varepsilon$ displacement, and Dutta and Pisula ~[SODA 2026] gave a
randomized algorithm finding a point of exact depth $\Omega(n/(d\log d\log\log d))$, which falls short of the desired 
$\Omega(n/d)$ depth. 

We give a deterministic, conceptually simple algorithm, polynomial in $n$ and $d$, that
returns an point of exact depth at least $n/(2(d+1))$ - improving upon the results 
of Cherapanamjeri as well as Dutta and Pisula, and within a factor 2 of the best 
possible. Further we give a polynomial proof of
depth. With sampling, the running time 
is independent of $n$.

Our method also turns the proof of depth into a Tverberg partition with
$\Omega(n/(d\log(2d)))$ parts, improving the dimension dependence in the
linear-in-$n$ guarantee of Har-Peled and Zhou [ESA 2021] and coming within a factor
$O(\log d)$ of Tverberg's theorem.

Lastly, our method finds colorful Carath\'eodory choices from
$O(d\log d)$ color classes, improving on the color bound of Mulzer and Stein
[SoCG 2014] and using at most $O(\log d)$ times the number of classes in B\'ar\'any's theorem.

All results follow one pattern: lift the points,
move them to a well-spread position by a Forster-type transform (radial isotropic positioning), 
solve the problem there, and pull the answer back.
\end{abstract}


\section{Introduction}\label{sec:intro}

A point $c$ is an \emph{$\alpha$-centerpoint} of a set $P$ of $n$ points in $\R^d$ if every closed halfspace containing $c$ contains at least $\alpha n$ points of $P$. Formally, the (Tukey, or halfspace) \emph{depth} of $c$ is the minimum number of points of $P$ in a closed halfspace containing $c$, and a point of depth at least $\alpha n$ is an $\alpha$-centerpoint with \emph{centrality} $\alpha$. The centerpoint theorem of Rado~\cite{Rado46}, a consequence of Helly's theorem~\cite{Matousek02}, states that a $1/(d+1)$-centerpoint always exists. The bound is tight: placing the points in $d+1$ equal clusters near the vertices of a simplex attains it. A centerpoint is thus a robust geometric median: no halfspace isolates it from more than a bounded fraction of the data.

\begin{figure}[tb]
\centering
\IfFileExists{figures/fig_forster.tex}{\input{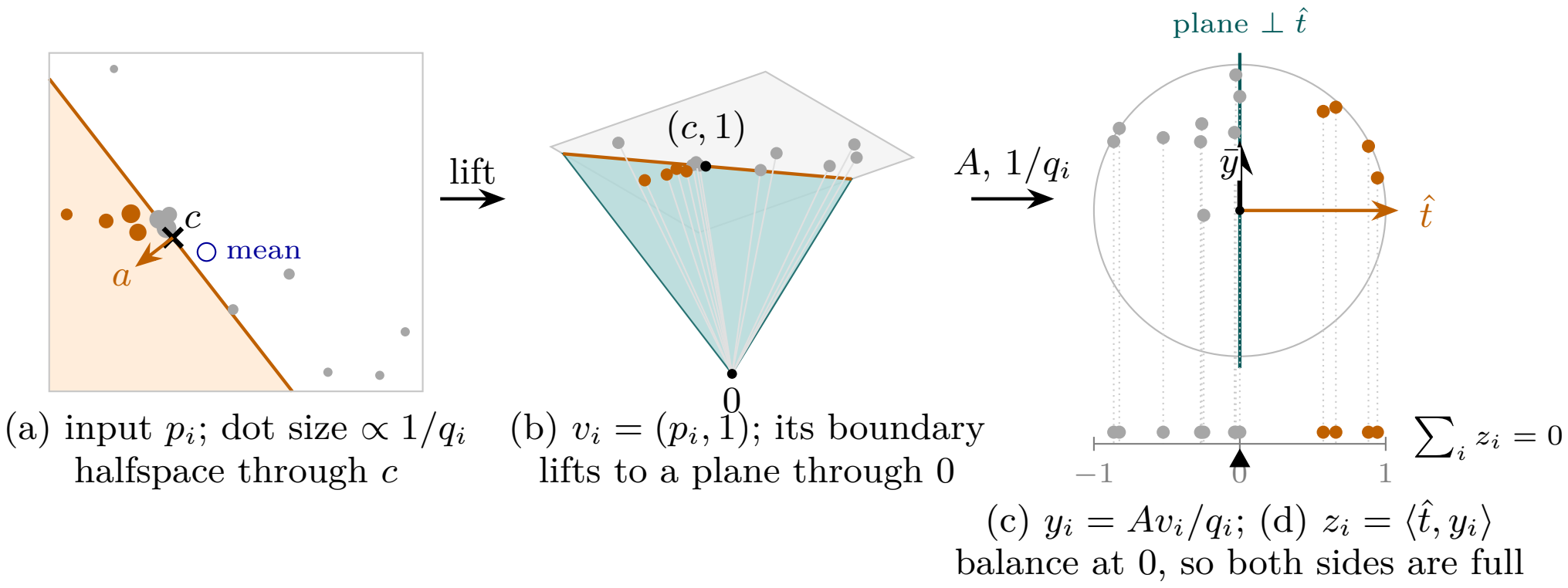}}{%
\begin{tikzpicture}[
  x=1bp,y=-1bp,
  panel text/.style={font=\fontsize{9}{10.5}\selectfont,inner sep=0pt},
  small text/.style={font=\fontsize{7}{8.5}\selectfont,inner sep=0pt},
  >=Stealth
]
\definecolor{forsterdot}{gray}{0.65}
\definecolor{forsterside}{rgb}{0.75,0.375,0}
\definecolor{forstershade}{rgb}{1,0.93,0.86}
\definecolor{forsterplane}{rgb}{0,0.35,0.35}
\definecolor{forsterplaneside}{rgb}{0.70,0.85,0.85}
\definecolor{forstermean}{rgb}{0,0,0.6}

\fill[forstershade] (11.26,14.40) -- (70.29,90.34) -- (11.26,90.34) -- cycle;
\draw[forsterside,line width=.8bp] (11.26,14.40) -- (70.29,90.34);
\draw[black!22,line width=.4bp] (11.26,8.13) rectangle (101.97,90.34);
\foreach \px/\py/\rad/\tone in {
  55.91/70.47/1.31/forsterdot,39.75/50.71/2.39/forsterdot,
  31.10/47.19/2.27/forsterside,15.51/47.36/1.43/forsterside,
  26.99/12.02/1.00/forsterdot,37.85/48.55/2.26/forsterdot,
  32.80/51.70/2.09/forsterside,25.09/48.95/1.78/forsterside,
  40.40/47.42/1.91/forsterdot,91.54/86.45/1.11/forsterdot,
  69.54/61.85/1.35/forsterdot,78.95/85.69/1.12/forsterdot,
  97.72/75.88/1.12/forsterdot%
}{
  \fill[\tone] (\px,\py) circle[radius=\rad bp];
}
\draw[line width=1.2bp] (39.01,55.27) -- (43.55,50.74)
                        (39.01,50.74) -- (43.55,55.27);
\node[panel text,anchor=base west] at (43.80,50.48) {$c$};
\draw[forstermean,line width=.4bp] (49.47,56.49) circle[radius=2.19bp];
\node[small text,forstermean,anchor=base west] at (53.99,57.99) {mean};
\draw[->,forsterside,line width=.8bp] (41.28,53.0) -- (32.11,60.13);
\node[panel text,forsterside,anchor=base west] at (26.26,64.71) {$a$};
\node[panel text,anchor=base] at (56.61,102.00) {(a) input $p_i$; dot size $\propto 1/q_i$};
\node[panel text,anchor=base] at (56.61,112.46) {halfspace through $c$};

\draw[->,line width=.8bp] (106.22,43.57) -- (122.10,43.57);
\node[panel text,anchor=base] at (114.16,39.85) {lift};

\path[draw=black!22,fill=black!4,line width=.4bp]
  (168.93,51.79) -- (221.11,33.53) -- (185.23,12.67) -- (133.10,30.92) -- cycle;
\path[draw=forsterplane,fill=forsterplaneside,line width=.4bp,opacity=.85]
  (177.09,86.09) -- (136.02,32.62) -- (206.15,38.75) -- cycle;
\draw[forsterside,line width=.8bp] (136.02,32.62) -- (206.15,38.75);
\foreach \px/\py/\tone in {
  184.03/36.59/forsterdot,169.15/35.46/forsterdot,163.63/36.28/forsterside,
  155.89/39.06/forsterside,149.48/29.96/forsterdot,167.48/35.37/forsterdot,
  166.03/36.88/forsterside,161.24/37.67/forsterside,168.36/34.69/forsterdot,
  207.34/33.56/forsterdot,187.89/32.48/forsterdot,200.79/35.60/forsterdot,
  206.80/30.36/forsterdot%
}{
  \draw[black!12,line width=.4bp] (177.09,86.09) -- (\px,\py);
  \fill[\tone] (\px,\py) circle[radius=1.49bp];
}
\fill (170.71,35.66) circle[radius=1.30bp];
\node[panel text,anchor=base west] at (160.78,28.90) {$(c,1)$};
\fill (177.09,86.09) circle[radius=1.20bp];
\node[panel text,anchor=base] at (177.09,95.28) {$0$};
\node[panel text,anchor=base] at (180.75,102.00) {(b) $v_i=(p_i,1)$; its boundary};
\node[panel text,anchor=base] at (180.75,112.46) {lifts to a plane through $0$};

\draw[->,line width=.8bp] (235.20,43.57) -- (255.33,43.57);
\node[panel text,anchor=base] at (245.27,37.60) {$A,\,1/q_i$};

\draw[black!27,line width=.4bp] (300.40,46.40) circle[radius=35.43bp];
\draw[forsterplane,line width=.8bp] (300.40,84.67) -- (300.40,8.13);
\node[small text,forsterplane,anchor=base] at (300.40,3.06) {plane $\perp\hat t$};
\def\ForsterProjectedPoints{%
  299.12/27.44/forsterdot,299.43/13.46/forsterdot,320.67/22.33/forsterside,
  333.82/38.49/forsterside,291.64/47.56/forsterdot,300.40/18.71/forsterdot,
  323.73/21.31/forsterside,331.64/30.78/forsterside,291.16/25.34/forsterdot,
  281.80/28.71/forsterdot,271.14/26.44/forsterdot,290.87/29.70/forsterdot,
  269.78/29.65/forsterdot}
\foreach \px/\py/\tone in \ForsterProjectedPoints
  \draw[black!20,line width=.4bp,dash pattern=on .4bp off 1bp]
    (\px,\py) -- (\px,103.09);
\foreach \px/\py/\tone in \ForsterProjectedPoints
  \fill[\tone] (\px,\py) circle[radius=1.59bp];
\draw[->,forsterside,line width=.8bp] (300.40,46.40) -- (338.95,46.40);
\node[panel text,forsterside,anchor=base west] at (343.80,50.32) {$\hat t$};
\draw[->,line width=1.2bp] (300.40,46.40) -- (300.40,29.39);
\node[panel text,fill=white,inner sep=.3bp,anchor=base west] at (294.94,37.14) {$\bar y$};
\fill (300.40,46.40) circle[radius=1.10bp];

\draw[black!50,line width=.4bp] (264.97,103.09) -- (335.83,103.09);
\foreach \px/\tick in {264.97/-1,300.40/0,335.83/1}{
  \draw[black!50,line width=.4bp] (\px,101.39) -- (\px,104.79);
  \node[small text,black!50,anchor=base] at (\px,112.40) {$\tick$};
}
\foreach \px/\py/\tone in \ForsterProjectedPoints
  \fill[\tone] (\px,100.26) circle[radius=1.59bp];
\fill (297.85,108.76) -- (302.95,108.76) -- (300.40,104.23) -- cycle;
\node[small text,anchor=base west] at (342.18,103.17) {$\sum_i z_i=0$};
\node[panel text,anchor=base] at (300.40,124.36)
  {(c) $y_i=Av_i/q_i$; (d) $z_i=\langle \hat t,y_i\rangle$};
\node[panel text,anchor=base] at (300.40,134.83) {balance at $0$, so both sides are full};
\end{tikzpicture}
}
\caption{The proof on a computed example ($n=13$). (a) The weighted mean $c$, with weights $1/q_i$ (dot size), and the halfspace through $c$ with the fewest points (orange); the plain mean is shown for comparison. (b) After the lift $v_i=(p_i,1)$, the boundary of every halfspace through $c$ lifts to a plane through the origin and $(c,1)$. (c) The Forster images $y_i=Av_i/q_i$ are unit vectors spread in all directions; the view is edge-on to that plane, whose normal is $\hat t$. (d) Their projections $z_i=\langle\hat t,y_i\rangle\in[-1,1]$ sum to zero, because $c$ is the weighted mean, and are spread out, because of the Forster map. Such numbers cannot all sit on one side, so the orange side contains many points: here $4\ge n\gamma/2\approx2.2$, where $\gamma$ is the smallest eigenvalue of $S$ for this sample (the algorithm certifies only $\gamma=(1-\eta)/r$).}
\label{fig:lift}
\end{figure}

Our main tool is the \emph{Forster transform}, also known as \emph{radial isotropic position}: a linear map after which the vectors, rescaled to unit length, point evenly in all directions, so that their average outer product is a multiple of the identity. Introduced by Forster~\cite{Forster02} for lower bounds in communication complexity and studied by Barthe~\cite{Barthe98}, it is a standard preprocessing step in learning~\cite{HardtMoitra13,DKT21,DTK22}, because it spreads a dataset without changing on which side of a hyperplane through the origin each point lies. Depth asks only about such sides, so the transform suits centerpoints; Cherapanamjeri~\cite{Cherapanamjeri24} was the first to use it for this purpose.

As robust candidates for the notion of the center of a pointset, centerpoints have a wide variety of applications~\cite{Matousek02, DBLP:journals/simods/LoeraH20, DBLP:journals/dcg/LoeraHOY21, DuttaPisula26}. Accordingly, the algorithmic question of  computing centerpoints is of importance in computational geometry and related areas. In the plane a centerpoint can be found in linear time~\cite{JadhavMukhopadhyay94}. In general dimension the centerpoints form the intersection of $O(n^d)$ halfspaces, so linear programming finds one in $n^{O(d)}$ time, and Chan~\cite{Chan04} computes a point of maximum depth in $O(n\log n)$ expected time in the plane and $O(n^{d-1})$ expected time for fixed $d\ge3$; see also Har-Peled and Jones~\cite{CHJ22}. Checking whether a given point is a centerpoint is coNP-hard when $d$ is part of the input~\cite{Teng91}: a single halfspace with few points is a short proof that the point is \emph{not} deep, but no short proof is known in general that \emph{all} halfspaces through it contain many points. All these algorithms take time exponential in $d$. 

The question we study, is how deep a point one can find in time polynomial in $d$.
For three decades, algorithms whose running time is polynomial in $d$ guaranteed
depth of order $1/d^2$, as reviewed below. Har-Peled and
Jones~\cite{HarPeledJones21} asked whether an $\Omega(1/d)$-centerpoint could be
computed in time polynomial in the dimension. This was answered first by the
breakthrough result of Cherapanamjeri~\cite{Cherapanamjeri24}, who obtained
depth $\Omega(1/d)$, although up to a displacement $\eps$ in every direction.
Later Dutta and Pisula obtained an exact depth of $\Omega(1/(d\log^2
d))$~\cite{DuttaPisula26} \footnote{A more accurate bound of $\Omega(1/(d\log
d\log\log d))$ is computed in the full
version~\cite{DuttaPisulaPreprint}.}. To our knowledge, no polynomial-time
algorithm was known that guarantees \emph{exact} depth of $\Omega(1/d)$ for every input.
Our main result on centerpoints, is a deterministic  algorithm with this guarantee in
\cref{thm:intro-center}, together with a sample-based algorithm that has almost 
the same depth guarantee and runs in time independent of the input size.

\paragraph*{Tverberg Partitions and colorful Choices}
Two other notions closely connected to 
centerpoint algorithms, are \emph{Tverberg's} theorem and the \emph{colorful Carath\'eodory} theorem.
A \emph{Tverberg partition} of $P$ consists of disjoint parts whose convex hulls share
a point $c$. Tverberg's theorem~\cite{Tverberg66} guarantees a partition into
$\lceil n/(d+1)\rceil$ parts. Every closed halfspace containing $c$ meets each
part, so a partition with $k$ parts certifies that $c$ has depth at least $k$.
This connection underlies the certified approximate-centerpoint algorithm of
Miller and Sheehy~\cite{MillerSheehy10} and motivates approximation algorithms
for computing Tverberg partitions~\cite{HarPeledZhou21}. Our centerpoint
algorithm gives a proof of depth consisting of a linear map and a second-moment
inequality, checkable in $O(nd^2+d^3)$ operations. We use this certificate to
construct a Tverberg partition with $\Omega(n/(d\log(2d)))$ parts through the same
point (\cref{thm:intro-tverberg}). To the best of our knowledge, this is the first 
polynomial algorithm (in $n,d$) for Tverberg partitions which beats the 
$O(n/d^2)$-bound on the number of colors, and is within a $O(\log d)$-factor 
of the best possible bound of $\lceil n/(d+1)\rceil$

B\'ar\'any's \emph{colorful Carath\'eodory} theorem~\cite{Barany82} states that if the
convex hull of each of $d+1$ color classes in $\R^d$ contains a point $c$, then
one can choose one point from each class so that the chosen points still contain
$c$ in their convex hull. In particular, this applies to any $d+1$ parts of a
Tverberg partition with common point $c$. Sarkaria~\cite{Sarkaria92} used the
colorful theorem to prove Tverberg's theorem. The connection has also been
used algorithmically~\cite{MMSS17,ChoudharyMulzer22}, and Mulzer and
Stein~\cite{MulzerStein18} studied approximation algorithms for colorful
choices. This motivates our question of how many color classes suffice to
find a colorful choice efficiently (\cref{thm:intro-colorful}).

\paragraph*{Our contribution} We prove three theorems. We count exact real-arithmetic operations, including square roots, and comparisons.

\begin{theorem}[Centerpoints]\label{thm:intro-center}
Let $P$ be a multiset of $n\ge1$ points in $\R^d$, with $d\ge1$.
\begin{enumerate}[(a)]
\item \emph{Time polynomial in $n$ and $d$.} A deterministic algorithm returns a point $c\in\conv(P)$ with 
$\depth_P(c)\ge n/(2(d+1))$, within a factor of two of the centerpoint theorem, using $O(n^4d^6\log^2(2n))$ 
arithmetic operations. The algorithm also returns a proof of depth that can be checked in 
$O(nd^2+d^3)$ arithmetic operations. 
\item \emph{Time independent of $n$.} Let $D=d+1$ and let $\eps,\delta\in(0,1]$. Given uniform
sampling access to $P$, run part (a) on $M=O(\eps^{-2}(D^2\log(2D)+D\log(1/\delta)))$
independent samples. The result is a $1/((2+\eps)D)$-centerpoint of $P$ with probability at
least $1-\delta$. The running time is $O(M^4D^6\log^2(2M))$, or
$\Ot(d^{14}\eps^{-8})$ for constant $\delta$.
\end{enumerate}
\end{theorem}
We prove part (a) in \cref{sec:algorithm}; it extends to weighted points and probability measures 
(\cref{sec:weighted}). Part (b) is proved in \cref{sec:sampling}; as for the earlier algorithms whose 
time depends on $d$ alone~\cite{CEMST96,HarPeledJones21}, its guarantee for $P$ cannot be checked without 
reading $P$. Its $d$-exponent is larger than the $\Ot(d^7)$ of Har-Peled and Jones~\cite{HarPeledJones21}, 
and for fixed $\eps$ and $\delta$ it guarantees centrality $\frac1{(2+\eps)(d+1)}$.
The analysis cannot give more than $n/(2(d+1))$ (\cref{rem:limit}).

\begin{theorem}[Tverberg partitions]\label{thm:intro-tverberg}
For every multiset $P$ of $n$ points in $\R^d$, a randomized algorithm partitions $P$ into $\Omega(n/(d\log(2d)))$ parts of size $O(d\log(2d))$ whose convex hulls all contain the point $c$ of \cref{thm:intro-center}(a), each part with explicit convex coefficients, using $O(n^4d^6\log^2(2n))$ arithmetic operations in expectation.
\end{theorem}
We prove it in \cref{sec:tc-tverberg}. Har-Peled and Zhou~\cite{HarPeledZhou21} obtain
$\Omega(n/(d^2\log d))$ parts, with explicit coefficients in weakly polynomial time.
Dutta and Pisula~\cite{DuttaPisula26} get $s$ parts with
high probability for $n\ge(16/3)s^2d\log(3s)$. Tverberg's theorem~\cite{Tverberg66}
guarantees $\lceil n/(d+1)\rceil$ parts.

Finally, a Forster-type normalization that keeps every color class centred gives colorful choices from few colors.

\begin{theorem}[Colorful Carath\'eodory]\label{thm:intro-colorful}
Let $F_1,\dots,F_k\subset\R^d$ be finite color classes with $N$ points in total, each given with a convex representation of the origin, and let $k\ge Cd\log(2d)$ with $C=8000$. A Las Vegas algorithm finds $x_i\in F_i$ $(i\in[k])$ with $0\in\conv\{x_1,\dots,x_k\}$, together with convex coefficients, using an expected $\mathrm{poly}(N,d)\cdot(1+\log\Lambda)$ arithmetic operations, where $\Lambda$ is the condition number defined in \cref{sec:colorful-proofs}. For $d+1$ classes it finds at most $d+1$ points whose convex hull contains the origin, with at most $O(\log d)$ points from any one original class.
\end{theorem}
We prove it in \cref{sec:tc-colorful}. Previous algorithms use $\Theta(d^2\log d)$ colors, in $d^{O(\log d)}$ time~\cite{MulzerStein18} or in randomized polynomial time~\cite{DuttaPisulaPreprint}. B\'ar\'any's theorem guarantees a colorful choice with $d+1$ colors~\cite{Barany82}.

\noindent\textbf{Approach: lift, transform, solve, pull back.} All three results follow these steps; \cref{fig:lift} shows them for centerpoints on an example.
\begin{enumerate}
\item \emph{Lift.} Replace each $p_i$ by $v_i=(p_i,1)\in\R^{d+1}$. A point $p_i$ lies in the halfspace $\{x:a^\top(x-c)\ge0\}$ exactly when $h^\top v_i\ge0$ for $h=(a,-a^\top c)$, and $c=\sum_i\theta_ip_i$ with $\theta_i\ge0$, $\sum_i\theta_i=1$ exactly when $(c,1)=\sum_i\theta_iv_i$. So both notions we need become linear in the same vectors. For colorful choices the target is the origin, and no lift is needed.
\item \emph{Transform.} Apply a linear map $A$ and rescale each vector by its own positive factor, $y_i=Av_i/q_i$. Neither operation changes on which side of a hyperplane through the origin a vector lies, nor whether a vector is a positive combination of others (transfer lemma, \cref{lem:transfer}). So we may choose $A$ and the $q_i$ to put the vectors in a good position: a \emph{spread family} (\cref{def:spread}), of norm at most one and with second moment bounded below in every direction, which is approximate isotropy from below.
\item \emph{Solve.} In the good position the problem is easy. For centerpoints, numbers in $[-1,1]$ that sum to zero and have large second moment take both signs often (counting lemma, \cref{lem:counting}); the numbers are the projections of the $y_i$ on the transformed normal of a halfspace through $c$. For Tverberg partitions and colorful choices, centred spread vectors can be cancelled with positive weights close to one (balancing lemma, \cref{lem:balance}).
\item \emph{Pull back.} The transfer lemma (\cref{lem:transfer}) carries the answer back to the original points: signs of $\langle t,y_i\rangle$ give the side of each $p_i$, and positive cancellations give convex combinations equal to $c$.
\end{enumerate}
The significant work is choosing the transform: the Forster decomposition by frame scaling for centerpoints and Tverberg partitions (\cref{lem:decomp}), and a color-respecting normalization for colorful choices (\cref{lem:color-normalization}).

For centerpoints, frame scaling~\cite{DR24} finds a subspace $V\subseteq\R^D$ holding at least an $r/D$ fraction of the lifted points and a map $A$ for which the unit vectors $y_i=Av_i/q_i$, $q_i=\|Av_i\|$, form a $\frac1{2r}$-spread family (\cref{lem:decomp}). The output is the weighted mean $c=\bigl(\sum_i p_i/q_i\bigr)/\bigl(\sum_i 1/q_i\bigr)$, and the counting lemma gives depth at least $m/(4r)\ge n/(4D)$. Lifting is classical; Mulzer and Werner~\cite{MulzerWerner13} use a different lifting argument for Tverberg points.
Spread alone does not give depth: unit vectors in exact radial isotropic position can all lie on one side of a hyperplane through the origin (\cref{rem:spread-not-balance}). Depth needs also \emph{balance}, $\sum_i\langle t,y_i\rangle=0$, for every halfspace through the output point. For the halfspace $\{x:a^\top(x-c)\ge0\}$ the transfer lemma gives $\sum_i\langle t,y_i\rangle=\sum_ia^\top(p_i-c)/q_i$, which vanishes for every $a$ exactly when $c$ is the weighted mean. The lift makes all these halfspaces linear in the same vectors, so one transform serves every candidate centre, and the weighted mean is the unique point at which balance holds for all of them.

\noindent\textbf{Related work} \Cref{tab:comparison} summarizes the results discussed below.

The founding result was the randomized algorithm of Clarkson, Eppstein, Miller, Sturtivant and Teng, based on iterated Radon points, which found a (roughly) $1/(4d^2)$-centerpoint with high probability in $\Ot(d^9)$ time. Miller and Sheehy derandomized it, giving the first deterministic algorithm with running time subexponential in $d$, namely $n^{O(\log d)}$; it guarantees an $\Omega(1/d^2)$-center while returning a polynomial-time checkable proof despite the coNP-hardness of testing centerpoints. Mulzer and Werner combined this with a lifting argument to obtain an $\Omega(1/d^3)$-centerpoint in $d^{O(\log d)}\,n$ time. Har-Peled and Jones later refined the randomized approach to roughly $1/d^2$ in $\Ot(d^7)$ time.

Cherapanamjeri connected the radial isotropic transform to centerpoints. For points in the unit ball, in time polynomial in $n$, $d$, $1/\eps$ and $\log(1/\delta)$, his algorithm computes a point $x$ such that for every direction $v$ some point within distance $\eps$ of $x$ has depth at least $n/(32d)$ in direction $v$. It keeps a candidate centre, shifts it to the origin, adds Gaussian noise of scale $\eps$, puts the points in radial isotropic position, and moves the centre along the average of the normalized points; it stops near a point where this average vanishes, a weighted mean whose weights depend on the point itself, hence the iteration. The guarantee holds for the perturbed points and transfers to $P$ only up to a displacement of order $\eps$, so it does not bound the exact depth of the returned point with respect to $P$. In our setting the transform acts on the lifted points and does not depend on the centre, so the centre is a closed formula. Dutta and Pisula's updated result reaches exact depth $\Omega(1/(d\log d\log\log d))$ using shallow Tverberg partitions, in $\widetilde{O}_w(d^{5.5})$ time for constant failure probability, where the subscript $w$ denotes weakly polynomial time.

\begin{table}[t]
\centering
\caption{Algorithms for approximate centerpoints in general dimension. Exact guarantees hold for $P$ itself. The Dutta--Pisula and sample-based running times are for constant failure probability.}
\label{tab:comparison}
\setlength{\tabcolsep}{3pt}
\small
\begin{tabular}{@{}llll@{}}
\toprule
Reference & Centrality & Exact & Running time \\
\midrule
LP; Chan~\cite{Chan04} & $1/(d+1)$ & yes & $n^{O(d)}$; $O(n^{d-1})$ expected \\
Clarkson, Eppstein, Miller,\\ \quad Sturtivant, Teng~\cite{CEMST96} & $\approx 1/(4d^2)$ & yes & $\Ot(d^9)$, randomized \\
Miller--Sheehy~\cite{MillerSheehy10} & $\Omega(1/d^2)$ & yes & $n^{O(\log d)}$ \\
Mulzer--Werner~\cite{MulzerWerner13} & $\Omega(1/d^3)$ & yes & $d^{O(\log d)}n$ \\
Har-Peled--Jones~\cite{HarPeledJones21} & $\approx 1/d^2$ & yes & $\Ot(d^7)$, randomized \\
Cherapanamjeri~\cite{Cherapanamjeri24} & $1/(32d)$ & no ($\eps$-slack) & $\mathrm{poly}(n,d,1/\eps)$, randomized \\
Dutta--Pisula~\cite{DuttaPisulaPreprint} & $\Omega(1/(d\log d\log\log d))$ & yes & $\widetilde{O}_w(d^{5.5})$, randomized \\
\textbf{This paper}, \cref{thm:intro-center}(a) & $\lceil n/(2(d+1))\rceil/n$ & yes & $\Ot(n^4d^6)$, deterministic \\
\textbf{This paper}, \cref{thm:intro-center}(b) & $1/((2+\eps)(d+1))$ & yes & $\Ot(d^{14}\eps^{-8})$, randomized \\
\bottomrule
\end{tabular}
\end{table}

{\bf Outline} ~\Cref{sec:prelims} collects definitions and tools, and \cref{sec:core} proves the weighted-mean lemma, the heart of the paper. \Cref{sec:algorithm,sec:sampling} give the algorithm, the improved constant and the sampling version, and \cref{sec:tc-tverberg,sec:tc-colorful} give Tverberg partitions and colorful choices. 

\section{Preliminaries}\label{sec:prelims}

Throughout, $P=(p_1,\dots,p_n)$ is a multiset of $n$ points in $\R^d$, with $n,d\ge1$. Repeated points are counted with multiplicity, and $D=d+1$. The notation $O(\cdot)$ hides absolute constants; $\Ot(\cdot)$ also hides polylogarithmic factors. For a multiset $P$ and a set $H$, write $\#_P(H)=|\{i: p_i\in H\}|$. For symmetric matrices, $M\succeq N$ means that $M-N$ is positive semidefinite; thus $M\succeq\gamma I_r$ says $u^\top M u\ge\gamma\|u\|^2$ for every $u\in\R^r$. Norms are Euclidean unless indicated.

\begin{definition}[Depth]\label{def:depth}
The depth of $c\in\R^d$ with respect to $P$ is $\depth_P(c)=\min\#_P(H)$ over all closed halfspaces $H\ni c$. A point is an \emph{$\alpha$-centerpoint} of $P$ if its depth is at least $\alpha n$.
\end{definition}

\begin{observation}\label{obs:through-c}
If $H=\{x: a^\top x\ge b\}$ with $a\neq 0$ contains $c$, then $H_c=\{x: a^\top(x-c)\ge 0\}$ satisfies $H_c\subseteq H$. Hence $\depth_P(c)=\min_{a\neq 0}|\{i: a^\top(p_i-c)\ge 0\}|$.
\end{observation}
\begin{proof}
Since $c\in H$, $a^\top c\ge b$, so $a^\top x\ge a^\top c$ implies $a^\top x\ge b$.
\end{proof}

\noindent\textbf{The lift.} Let $v_i=(p_i,1)\in\R^D$ be the \emph{lifted point} of $p_i$; no $v_i$ is zero, even if $p_i=0$. For $a\in\R^d$ and $c\in\R^d$ put $\ell(x)=a^\top(x-c)$ and $h=(a,-a^\top c)\in\R^D$. Then
\begin{equation}\label{eq:lift}
  h^\top v_i=a^\top p_i-a^\top c=\ell(p_i),
\end{equation}
so membership of $p_i$ in $H_c$ is the sign of a linear functional of $v_i$.

\noindent\textbf{Transfer.} The pull-back step rests on the following lemma: the side of a hyperplane through the origin and a positive combination both survive a linear map and a positive rescaling of each vector.

\begin{lemma}[Transfer]\label{lem:transfer}
Let $V\subseteq\R^N$ be a subspace, $A:V\to\R^r$ a linear isomorphism, and for $i$ in a finite index set let $w_i\in V$, $q_i>0$ and $y_i=Aw_i/q_i$.
\begin{enumerate}[(i)]
\item \emph{Linear functionals carry over.} The value of any linear functional at an original vector equals the value of a linear functional at the corresponding transformed vector, times the positive factor $q_i$. In symbols: for every linear functional $h$ on $V$, the vector $t=(A^{-1})^\top h\in\R^r$ satisfies $t^\top y_i=h(w_i)/q_i$ for all $i$.
\item \emph{Linear combinations carry over.} A linear combination of the transformed vectors lies in the image of a subspace exactly when the linear combination of the original vectors with each coefficient divided by $q_i$ lies in that subspace. In symbols: for every subspace $U\subseteq V$ and all real $a_i$, $\sum_ia_iy_i\in AU$ if and only if $\sum_i(a_i/q_i)w_i\in U$.
\end{enumerate}
For lifted points $w_i=v_i$ this gives the two facts we use.
\begin{enumerate}[(a)]
\item \emph{Halfspace membership is preserved.} Whether a point lies in a halfspace whose boundary passes through $c$ is determined by the sign of a linear functional at its transformed vector. In symbols: for every $a\in\R^d$ there is $t\in\R^r$ with $t^\top y_i=a^\top(p_i-c)/q_i$, so $t^\top y_i$ and $a^\top(p_i-c)$ have the same sign.
\item \emph{Convex combinations are preserved.} A nonnegative combination of the transformed vectors is a multiple of $A(c,1)$ exactly when $c$ is a convex combination of the original points, with coefficients proportional to the weights divided by the $q_i$. In symbols: if $(c,1)\in V$ and the $a_i\ge0$ are not all zero, then $\sum_ia_iy_i\in\operatorname{span}\{A(c,1)\}$ if and only if $c=\sum_i\theta_ip_i$ with $\theta_i=(a_i/q_i)/\sum_j(a_j/q_j)$.
\end{enumerate}
\end{lemma}
\begin{proof}
(i) $t^\top Aw=h^\top A^{-1}Aw=h(w)$ for $w\in V$; divide by $q_i$. (ii) $\sum_ia_iy_i=A\sum_i(a_i/q_i)w_i$, and $A$ is injective. For (a), apply (i) to $h=(a,-a^\top c)$ and use \eqref{eq:lift}. For (b), apply (ii) with $U=\operatorname{span}\{(c,1)\}$: $\sum_i(a_i/q_i)v_i=\lambda(c,1)$, and the last coordinate gives $\lambda=\sum_ia_i/q_i>0$.
\end{proof}

\noindent\textbf{Spread families.} The good position that every part of the paper produces or uses is the following.

\begin{definition}[Spread family]\label{def:spread}
Let $\gamma>0$. Vectors $y_i\in\R^r$ ($i\in J$) with weights $\omega_i>0$ and $\Omega=\sum_{i\in J}\omega_i$ form a \emph{$\gamma$-spread family} if $\|y_i\|\le1$ for all $i$ and $\frac1\Omega\sum_{i\in J}\omega_iy_iy_i^\top\succeq\gamma I_r$; unweighted means $\omega_i=1$. Independent random vectors $Y_1,\dots,Y_k\in\R^s$ form a $\gamma$-spread family if $\|Y_i\|\le1$ and $\frac1k\sum_i\mathbb E(Y_iY_i^\top)\succeq\gamma I_s$. A family is \emph{centred} if $\sum_i\omega_iy_i=0$, respectively $\mathbb EY_i=0$ for every $i$.
\end{definition}
The averaged matrix has trace at most $1$, so always $\gamma\le1/r\le1$.

\noindent\textbf{Radial isotropic position and frame scaling.} For a subspace $V$ of dimension $r$, a linear isomorphism $A:V\to\R^r$, and nonzero vectors $x\in V$, write $f_A(x)=Ax/\|Ax\|$. A finite multiset $X\subset V$ is in \emph{radial isotropic position under $A$} if $\frac{1}{|X|}\sum_{x\in X} f_A(x)f_A(x)^\top=I_r/r$. Radial isotropic position goes back to Forster~\cite{Forster02} and Barthe~\cite{Barthe98}; algorithms include~\cite{HardtMoitra13,AKS20,DTK22,DR24,JLT25}, and the classical fixed-point iteration is the M-estimator of scatter of Tyler~\cite{Tyler87}. A transform of all of $\R^D$ need not exist when many points lie in a proper subspace. For example, for the vectors $e_1,e_1,e_1,e_2$ in $\R^2$, every $A$ maps the three copies of $e_1$ to the same unit vector $u$, so the averaged matrix $M$ satisfies $u^\top Mu\ge3/4>1/2$. \emph{Frame scaling} generalizes radial isotropic position to prescribed norms, and its algorithm reports such subspaces. We use it in the following form.

\begin{theorem}[Frame scaling {\cite[Theorem~1.3]{DR24}}]\label{thm:dr}
There is a deterministic algorithm that, given $U=(u_1,\dots,u_m)\in\R^{r\times m}$ of rank $r$, marginals $a\in\R^m$ with $a_j>0$ and $\sum_ja_j=r$, and $\eps\in(0,1)$, performs $O(m^3\log(2m/\eps))$ iterations of $\mathrm{poly}(m,r)$ arithmetic operations and comparisons, and returns one of the following:
\begin{enumerate}
\item a vector $z\in\R^m$ with $z_j>0$ such that, with $G=U\operatorname{diag}(z)U^\top$, the leverage scores $\tau_j=z_ju_j^\top G^{-1}u_j$ satisfy $\|\tau-a\|_2\le\eps$; or
\item a set $T\subseteq[m]$ with $\sum_{j\in T}a_j>\operatorname{rank}(u_j:j\in T)$, which shows that no exact scaling exists.
\end{enumerate}
\end{theorem}

\section{The weighted-mean lemma}\label{sec:core}

In the terms of the approach of \cref{sec:intro}, this section is the \emph{solve} and \emph{pull back} steps for centerpoints, for a transform that is given: \cref{lem:counting} solves, and \cref{lem:transfer}(a) pulls back. \Cref{sec:algorithm} computes the transform. The heart of the argument is a statement about real numbers.

\begin{lemma}[Balanced bounded numbers take both signs]\label{lem:counting}
Let $z_1,\dots,z_m\in[-1,1]$ and weights $\omega_i>0$ with $\Omega=\sum_i\omega_i$ satisfy $\sum_i\omega_iz_i=0$ and $\sum_i\omega_iz_i^2\ge\gamma\Omega$ for some $\gamma>0$. Then $\omega(\{i: z_i>0\})\ge\gamma\Omega/2$ and $\omega(\{i: z_i<0\})\ge\gamma\Omega/2$, where $\omega(I)=\sum_{i\in I}\omega_i$. For $\omega_i=1$ these are $m\gamma/2$ indices each.
\end{lemma}
\begin{proof}
Since $|z_i|\le 1$ we have $z_i^2\le|z_i|$. Since $\sum_i\omega_iz_i=0$, the positive and the negative entries carry the same weighted absolute sum, so $\sum_i\omega_i|z_i|=2\sum_{z_i>0}\omega_iz_i$. Each positive entry is at most $1$. Hence
\[
  \gamma\Omega\;\le\;\sum_i\omega_iz_i^2\;\le\;\sum_i\omega_i|z_i|\;=\;2\sum_{z_i>0}\omega_iz_i\;\le\;2\,\omega(\{i:z_i>0\}).
\]
Applying the same argument to $-z_1,\dots,-z_m$ bounds the negative entries.
\end{proof}

The bound is tight: if half of the $z_i$ equal $1$ and half equal $-1$, then $\gamma=1$ and exactly $m/2$ entries are positive.

\begin{proposition}[From second moments to depth]\label{prop:weighted-mean}
Let $V\subseteq\R^D$ be a subspace of dimension $r\ge 1$, let $J\subseteq[n]$ be nonempty with $v_i\in V$ for all $i\in J$, and let $m=|J|$. Let $A:V\to\R^r$ be a linear isomorphism, $q_i>0$ and $\omega_i>0$ ($i\in J$), $\Omega=\sum_{i\in J}\omega_i$, and suppose that the vectors $y_i=Av_i/q_i$ form a $\gamma$-spread family with weights $\omega_i$; that is,
\begin{equation}\label{eq:premises}
  \|y_i\|\le 1\ \ (i\in J)\qquad\text{and}\qquad S:=\frac1\Omega\sum_{i\in J}\omega_iy_iy_i^\top\succeq\gamma I_r.
\end{equation}
Define
\begin{equation}\label{eq:center}
  c=\frac{\sum_{i\in J}\omega_ip_i/q_i}{\sum_{i\in J}\omega_i/q_i}.
\end{equation}
Then every closed halfspace containing $c$ has weight at least $\gamma\Omega/2$ on $\{p_i: i\in J\}$. In the unweighted case $\omega_i=1$, it contains at least $m\gamma/2$ of these points.
\end{proposition}
The lower bound $S\succeq\gamma I_r$ says that the $y_i$ span $\R^r$ robustly: their squared projections on every unit vector average at least $\gamma$. A matching upper bound would make them nearly isotropic, with almost equal squared projection in every direction; the proof needs only the lower bound.
\begin{proof}
Let $H$ be an arbitrary closed halfspace containing $c$, with inner normal $a\ne0$. By 
Observation~\ref{obs:through-c}, $H$ contains the halfspace $H_c=\{x:\ell(x)\ge 0\}$ with 
$\ell(x)=a^\top(x-c)$, whose boundary passes through $c$; so it suffices to count the points of $J$ in $H_c$.

\emph{Transfer.} By the transfer lemma (\cref{lem:transfer}(a)) there is $t\in\R^r$ with
\begin{equation}\label{eq:tyi}
  t^\top y_i=\frac{\ell(p_i)}{q_i}\qquad(i\in J).
\end{equation}

\emph{Degenerate case.} If $t=0$, then $\ell(p_i)=0$ for all $i\in J$, so all of $J$ lies on the boundary of $H_c$ and hence in $H_c$; and $\Omega\ge\gamma\Omega/2$, since $\gamma\le1$.

\emph{Balance.} Let $t\neq0$ and $z_i=t^\top y_i/\|t\|$. Then $|z_i|\le\|y_i\|\le 1$. With $W=\sum_{i\in J}\omega_i/q_i$, \eqref{eq:tyi} and \eqref{eq:center} give
\[
  \sum_{i\in J}\omega_iz_i=\frac{1}{\|t\|}\sum_{i\in J}\frac{\omega_ia^\top(p_i-c)}{q_i}
  =\frac{1}{\|t\|}\,a^\top\Bigl(\sum_{i\in J}\frac{\omega_ip_i}{q_i}-Wc\Bigr)=0.
\]

\emph{Spread.} By \eqref{eq:premises}, $\frac1\Omega\sum_{i\in J}\omega_iz_i^2=t^\top S t/\|t\|^2\ge\gamma$.

\emph{Count.} By the counting lemma (\cref{lem:counting}), the indices $i\in J$ with $z_i>0$ have weight at least $\gamma\Omega/2$. Since $q_i>0$, \eqref{eq:tyi} gives $\ell(p_i)>0$ for each of them, so $p_i\in H_c\subseteq H$.
\end{proof}

The proof uses two properties of the $y_i$: \emph{spread}, which comes from the Forster decomposition, and \emph{balance}, which comes from the choice of $c$. One might hope that spread alone forces depth, so that any reasonable centre, such as the plain mean, would do. The next remark shows that neither ingredient can be dropped: spread without balance gives no depth at all, and $c$ is the only point at which every halfspace through it balances.

\begin{remark}[Spread without balance; uniqueness of $c$]\label{rem:spread-not-balance}
Second-moment spread alone implies nothing about depth. (i) For $k\ge2$, let $u_j=(\cos\varphi_j,\sin\varphi_j)$ with $\varphi_j=(j+\tfrac12)\pi/k$, $j=0,\dots,k-1$. The doubled angles $2\varphi_j$ are equally spaced around the circle, so $\sum_j\cos2\varphi_j=\sum_j\sin2\varphi_j=0$, which is exactly $\frac1k\sum_ju_ju_j^\top=\frac12I_2$: the vectors are in exact radial isotropic position. Yet $\sin\varphi_j>0$ for all $j$, so the closed halfspace $\{x:x_2\le0\}$ through the origin contains none of them.
(ii) If $c'\in\R^d$ satisfies $\sum_{i\in J}a^\top(p_i-c')/q_i=0$ for every $a\in\R^d$, then $\sum_{i\in J}p_i/q_i=c'\sum_{i\in J}1/q_i$, so $c'=c$. Thus \eqref{eq:center} is the only centre for which the balance step in the proof of \cref{prop:weighted-mean} holds in every direction; for any other point, such as the unweighted mean, some halfspace through it has $\sum_iz_i\neq0$ and the counting argument does not apply.
\end{remark}

\section{The algorithm}\label{sec:algorithm}

We first compute the Forster decomposition by frame scaling. The proofs of \cref{sec:algorithm,sec:sampling} are in \cref{sec:centre-proofs}. We allow weights $\omega_i>0$ already here, since \cref{sec:weighted} uses them; the unweighted case is $\omega_i=1$. A map $A:V\to\R^r$ is represented by a basis $B\in\R^{D\times r}$ of $V$ and a symmetric positive definite $G\in\R^{r\times r}$, through $A(Bx)=G^{-1/2}x$; the matrix $G^{-1/2}$ is never formed. The following lemma is the Forster decomposition of Diakonikolas, Kane and Tzamos~\cite{DKT21}, \cite[Proposition~7.1]{DTK22}, computed here deterministically with frame scaling; the reduction is standard, and we give its proof in \cref{sec:decomp-proof} for completeness.

\begin{lemma}[Forster decomposition by frame scaling]\label{lem:decomp}
Let $v_1,\dots,v_n\in\R^D$ be nonzero, $\omega_1,\dots,\omega_n>0$, and $\eta\in(0,1)$. There is a deterministic algorithm that makes at most $D$ calls to the algorithm of \cref{thm:dr} and returns a subspace $V\ne\{0\}$ of dimension $r$, a basis $B$ of $V$ and a symmetric positive definite $G\in\R^{r\times r}$, such that, with $J=\{i:v_i\in V\}$, $\Omega=\sum_{i\in J}\omega_i$ and $A(Bx)=G^{-1/2}x$:
\begin{enumerate}
\item $\Omega\ge\frac rD\sum_{i=1}^n\omega_i$, and
\item $\frac1\Omega\sum_{i\in J}\omega_if_A(v_i)f_A(v_i)^\top\succeq\frac{1-\eta}{r}I_r$; that is, the unit vectors $f_A(v_i)$, $i\in J$, form a $\frac{1-\eta}r$-spread family with weights $\omega_i$.
\end{enumerate}
\end{lemma}
We denote by $T_F(n,D,\eta)$ the number of arithmetic operations of this algorithm. With schoolbook matrix arithmetic, $T_F(n,D,\eta)=O(n^4D^6\log(2n)\,\log(2n/\eta))$; \cref{sec:decomp-proof} derives this bound and discusses improvements.

\begin{figure}[t]
\centering
\fbox{\begin{minipage}{0.94\linewidth}
\textsc{CertifiedCenterpoint}$(P;\ \eta)$ \hfill \emph{default $\eta=1/2$}
\begin{enumerate}
\item Set $D=d+1$ and $v_i=(p_i,1)$ for $i\in[n]$.
\item Compute the Forster decomposition of \cref{lem:decomp} with weights $\omega_i=1$ and accuracy $\eta$: a basis $B\in\R^{D\times r}$ of $V$ (rank $r\ge1$) and a positive definite $G\in\R^{r\times r}$. Let $J=\{i:v_i\in V\}$, $m=|J|$, and $v_i=Bx_i$ for $i\in J$.
\item For $i\in J$: $q_i\leftarrow(x_i^\top G^{-1}x_i)^{1/2}$, which is $\|Av_i\|$ for $A(Bx)=G^{-1/2}x$.
\item Return $c=\bigl(\sum_{i\in J}p_i/q_i\bigr)/\bigl(\sum_{i\in J}1/q_i\bigr)$ and the proof of depth $\mathcal C=(B,G,J)$.
\end{enumerate}
\end{minipage}}
\caption{The algorithm. It is deterministic; the verifier's threshold is $\gamma=(1-\eta)/r$, which is $1/(2r)$ by default.}
\label{alg:main}
\end{figure}

The output comes with the triple $\mathcal C=(B,G,J)$, a proof of depth that anyone can check in $O(nd^2+d^3)$ arithmetic operations without trusting the routine that produced it (\cref{sec:verify}).

\begin{lemma}[Correctness]\label{lem:correct}
The output $c$ of \cref{alg:main} lies in $\conv(P)$ and has $\depth_P(c)\ge(1-\eta)\,n/(2D)$.
\end{lemma}
\begin{lemma}[Cost]\label{lem:cost}
Besides the call of \cref{lem:decomp}, \cref{alg:main} and the verifier each perform $O(nD^2+D^3)$ arithmetic operations, including $m$ square roots.
\end{lemma}
\begin{proof}[Proof of \cref{thm:intro-center}(a)]
Run \cref{alg:main} with $\eta=(2n)^{-1}$. By \cref{lem:correct}, we have $c\in\conv(P)$. Let $x=n/(2D)$, 
a multiple of $1/(2D)$. The depth is an integer at least 
$x-\frac1{4D}$, and $\lceil x\rceil-x\le1-\frac1{2D}$ gives $x-\frac1{4D}>\lceil x\rceil-1$; 
so the depth is at least $\lceil x\rceil$.
The proof of depth is checked as in \cref{sec:verify}, and the algorithm makes no random choices. By \cref{lem:cost} 
it performs $T(n,d)=T_F(n,d+1,(2n)^{-1})+O(nd^2+d^3)=O(n^4d^6\log^2(2n))$ arithmetic operations, since $\log(2n/\eta)=\log(4n^2)$.
\end{proof}
\section{Work polynomial in the dimension}\label{sec:sampling}

Running times stated in $d$ alone, such as $\Ot(d^9)$ for the algorithm of~\cite{CEMST96} and $\Ot(d^7)$ for Har-Peled and Jones~\cite{HarPeledJones21}, are obtained by first replacing $P$ with a random sample whose size depends only on $d$, and running the algorithm on the sample. We do the same; the only randomness is in the sample.

Relative approximations~\cite{HarPeledSharir11} transfer sample depth to $P$ (\cref{lem:relative-depth}). A sample depth of $\beta|S_0|$ gives population depth at least $\beta n/(1+\tau)$ when the sample is a relative $(\beta/(1+\tau),\tau)$-approximation. For $\beta=1/(2D)$ and $\tau=\eps/2$, this proves the depth in \cref{thm:intro-center}(b). The sample-size and running-time bounds are proved in \cref{sec:centre-proofs}. The certificate applies to the sample, and the guarantee for $P$ holds with probability at least $1-\delta$.

\section{Tverberg partitions}\label{sec:tc-tverberg}

Let $c$ be the weighted mean computed by \cref{thm:intro-center}(a).
A Tverberg partition through $c$ splits $P$ into disjoint parts whose convex hulls all contain $c$.
With $s$ parts it certifies depth at least $s$.
The index set $J$ is already one such part, since $c$ is a convex combination of all $p_i$, $i\in J$, by \eqref{eq:center}.
To get many parts we cut $J$ into small disjoint blocks and make each block contain $c$ on its own, in three steps.
\begin{enumerate}
\item \textbf{Projection (\cref{lem:projected}).}
The sum of the unit vectors $y_i$ is a positive multiple of $A(c,1)$, which suffices for the centerpoint because the halfspace normals are orthogonal to $A(c,1)$.
A Tverberg part needs a nonzero, nonnegative combination of its $y_i$ that is a multiple of $A(c,1)$.
Projecting onto $A(c,1)^\perp$ gives vectors $g_i$ that sum to zero.
The condition is then that the $g_i$ of the block have a weighted vector sum of zero with nonnegative weights, at least one positive.
\item \textbf{Balancing (\cref{lem:balance}).}
In a random block the $g_i$ almost cancel, since their sum has mean zero, and weights close to $1$ remove the remainder exactly once the block has $O(d\log(2d))$ vectors, which gives $\Omega(n/(d\log(2d)))$ parts.
\item \textbf{Disjointness.}
Restricting each draw to its own block keeps the parts disjoint.
\end{enumerate}

\begin{figure}[t]
\centering
\IfFileExists{figures/fig_projection.tex}{\input{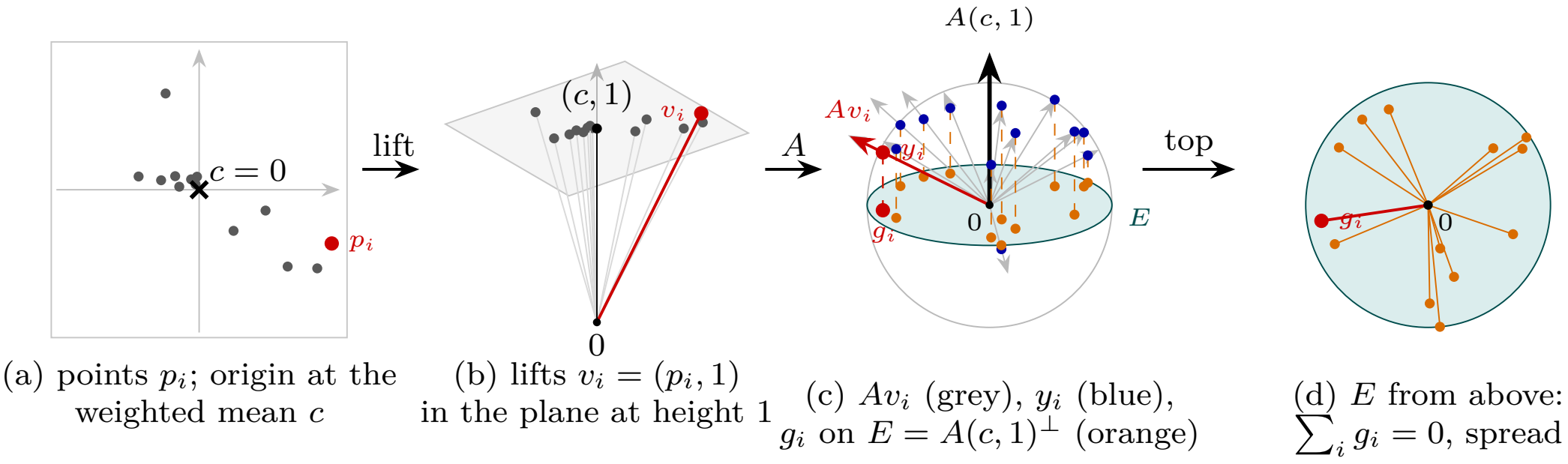}}{%
\begin{tikzpicture}[
  x=1bp,y=-1bp,>=Stealth,
  panel text/.style={font=\fontsize{8.1}{9.5}\selectfont,inner sep=0pt},
  small text/.style={font=\fontsize{6.3}{7.5}\selectfont,inner sep=0pt}
]
\definecolor{projdot}{gray}{0.35}
\definecolor{projred}{rgb}{0.8,0,0}
\definecolor{projblue}{rgb}{0,0,0.65}
\definecolor{projorange}{rgb}{0.85,0.425,0}
\definecolor{projplane}{rgb}{0,0.30,0.30}
\definecolor{projplanefill}{rgb}{0.86,0.93,0.93}

\draw[black!22,line width=.36bp] (11.48,10.41) rectangle (85.43,84.36);
\draw[->,black!25,line width=.36bp] (12.75,47.38) -- (83.64,47.38);
\draw[->,black!25,line width=.36bp] (48.45,83.08) -- (48.45,12.20);
\foreach \px/\py in {
  57.05/57.66,47.56/46.03,42.46/43.99,33.31/44.07,40.06/23.31,
  46.44/44.78,43.48/46.62,38.94/45.01,47.92/44.12,77.98/67.04,
  65.05/52.59,70.58/66.59,81.60/60.82
}{
  \fill[projdot] (\px,\py) circle[radius=1.25bp];
}
\fill[projred] (81.60,60.82) circle[radius=1.79bp];
\node[small text,projred,anchor=base west] at (85.66,61.56) {$p_i$};
\draw[line width=1.08bp] (46.41,49.42) -- (50.49,45.34)
                         (46.41,45.34) -- (50.49,49.42);
\node[panel text,anchor=base west] at (50.72,45.12) {$c=0$};
\node[panel text,anchor=base] at (48.45,96.12) {(a) points $p_i$; origin at the};
\node[panel text,anchor=base] at (48.45,105.53) {weighted mean $c$};
\draw[->,line width=.72bp] (89.25,42.28) -- (103.53,42.28);
\node[panel text,anchor=base] at (97.20,38.94) {lift};

\path[draw=black!22,fill=black!4,line width=.36bp]
  (140.89,48.91) -- (185.77,33.21) -- (154.91,15.26) -- (110.03,30.96) -- cycle;
\foreach \px/\py in {
  157.51/32.77,146.78/31.96,142.77/32.54,137.19/34.53,132.55/27.98,
  145.55/31.88,144.51/32.98,141.04/33.54,146.19/31.40,174.37/30.55,
  160.32/29.79,169.62/32.06,173.99/28.26
}{
  \draw[black!15,line width=.36bp] (147.90,80.53) -- (\px,\py);
  \fill[projdot] (\px,\py) circle[radius=1.25bp];
}
\draw[->,black!30,line width=.36bp] (147.90,80.53) -- (147.90,15.64);
\draw[projred,line width=.72bp] (147.90,80.53) -- (173.99,28.26);
\fill[projred] (173.99,28.26) circle[radius=1.79bp];
\node[small text,projred,anchor=base west] at (163.50,29.16) {$v_i$};
\draw[line width=.36bp] (147.90,80.53) -- (147.90,32.08);
\fill (147.90,32.08) circle[radius=1.25bp];
\node[panel text,anchor=base] at (147.90,26.01) {$(c,1)$};
\fill (147.90,80.53) circle[radius=.99bp];
\node[panel text,anchor=base] at (147.90,88.80) {$0$};
\node[panel text,anchor=base] at (147.90,96.12) {(b) lifts $v_i=(p_i,1)$};
\node[panel text,anchor=base] at (147.90,105.53) {in the plane at height $1$};
\draw[->,line width=.72bp] (189.97,42.28) -- (204.25,42.28);
\node[panel text,anchor=base] at (197.11,38.94) {$A$};

\draw[black!27,line width=.36bp] (246.07,51.21) circle[radius=30.60bp];
\path[draw=projplane,fill=projplanefill,line width=.36bp]
  (246.07,51.21) ellipse[x radius=30.60bp,y radius=10.10bp];
\foreach \px/\py in {
  234.61/22.89,249.04/26.85,267.08/33.03,273.41/37.41,250.68/68.41,
  252.43/33.56,262.43/24.74,270.53/32.42,246.48/41.24,216.18/24.34,
  219.40/35.20,224.10/22.57,210.65/33.74
}{
  \draw[->,black!27,line width=.36bp] (246.07,51.21) -- (\px,\py);
}
\draw[->,line width=1.08bp] (246.07,51.21) -- (246.07,12.96);
\node[small text,anchor=base] at (246.07,6.34) {$A(c,1)$};
\def\ProjectionPoints{%
  236.25/26.96/43.33,249.11/26.35/54.80,267.31/32.82/53.61,
  270.65/38.79/45.63,249.03/62.25/61.26,252.55/33.21/57.13,
  262.37/24.87/46.52,269.66/33.08/46.57,246.48/41.14/59.32,
  223.79/31.19/46.47,222.74/37.21/54.42,229.60/29.74/44.15,
  219.40/38.05/52.51}
\foreach \px/\unitY/\projY in \ProjectionPoints
  \draw[projorange,dashed,line width=.36bp] (\px,\unitY) -- (\px,\projY);
\foreach \px/\unitY/\projY in \ProjectionPoints {
  \fill[projblue] (\px,\unitY) circle[radius=1.25bp];
  \fill[projorange] (\px,\projY) circle[radius=1.25bp];
}
\draw[->,projred,line width=.72bp] (246.07,51.21) -- (211.11,33.96);
\node[small text,projred,anchor=base west] at (204.29,29.27) {$Av_i$};
\draw[projred,dashed,line width=.36bp] (219.40,38.05) -- (219.40,52.51);
\fill[projred] (219.40,38.05) circle[radius=1.79bp];
\fill[projred] (219.40,52.51) circle[radius=1.79bp];
\node[small text,projred,anchor=base west] at (223.46,38.79) {$y_i$};
\node[small text,projred,anchor=base west] at (216.23,59.27) {$g_i$};
\fill (246.07,51.21) circle[radius=.99bp];
\node[small text,anchor=base west] at (240.23,57.52) {$0$};
\node[small text,projplane,anchor=base west] at (280.34,56.41) {$E$};
\node[panel text,anchor=base] at (246.07,101.22) {(c) $Av_i$ (grey), $y_i$ (blue),};
\node[panel text,anchor=base] at (246.07,110.63) {$g_i$ on $E=A(c,1)^\perp$ (orange)};

\draw[->,line width=.72bp] (284.32,42.28) -- (307.52,42.28);
\node[panel text,anchor=base] at (295.92,37.37) {top};

\path[draw=projplane,fill=projplanefill,line width=.36bp]
  (355.72,51.21) circle[radius=30.60bp];
\foreach \px/\py in {
  345.90/27.29,358.75/62.07,376.96/58.50,380.30/34.30,358.68/81.66,
  362.20/69.16,372.01/37.01,379.31/37.13,356.13/75.82,333.43/36.83,
  332.39/60.98,339.25/29.82,329.05/55.16
}{
  \draw[projorange,line width=.36bp] (355.72,51.21) -- (\px,\py);
  \fill[projorange] (\px,\py) circle[radius=1.25bp];
}
\draw[projred,line width=.72bp] (355.72,51.21) -- (329.05,55.16);
\fill[projred] (329.05,55.16) circle[radius=1.79bp];
\node[small text,projred,anchor=base west] at (333.11,55.90) {$g_i$};
\fill (355.72,51.21) circle[radius=1.17bp];
\node[small text,anchor=base west] at (357.99,57.52) {$0$};
\node[panel text,anchor=base] at (355.72,101.22) {(d) $E$ from above:};
\node[panel text,anchor=base] at (355.72,110.63) {$\sum_i g_i=0$, spread};
\end{tikzpicture}
}
\caption{The projection of \cref{lem:projected} on the example of \cref{fig:lift} ($r=3$), with the origin at $c$.
(a) The points $p_i$ and $c$. (b) The lifts $v_i$ and $(c,1)$.
(c) The images $Av_i$ (grey) and the unit vectors $y_i$ (blue). The vertical axis is the direction of $A(c,1)$ and of $\sum_i y_i$, and dropping each $y_i$ onto $E=A(c,1)^\perp$ gives $g_i$ (orange). One point is followed in red.
(d) The plane $E$ from above. The $g_i$ sum to zero and are spread, with smallest second moment $1/3\ge 1/(2r)$.}
\label{fig:projection}
\end{figure}

\noindent\textbf{Projection.} Use the output of \cref{alg:main} at the precision $\eta=(2n)^{-1}$ of \cref{thm:intro-center}(a).
Write $D=d+1$, $r=\dim V$, $m=|J|$, $v_i=(p_i,1)$, $q_i=\|Av_i\|$, and $y_i=Av_i/q_i$ for $i\in J$.
We have $m\ge nr/D$ and $S=\frac1m\sum_{i\in J} y_i y_i^\top\succeq \frac{1-\eta}{r}I_r\succeq \frac1{2r}I_r$.
Let $\Pi$ be the orthogonal projection of $\R^r$ onto $E=A(c,1)^\perp$.
\Cref{fig:projection} shows it on the example of \cref{fig:lift}.

\begin{lemma}[Projected vectors]\label{lem:projected}
Let $g_i=\Pi y_i$ for $i\in J$. Then
\begin{enumerate}
\renewcommand{\labelenumi}{(\roman{enumi})}
\item $\displaystyle \sum_{i\in J}g_i=0,\qquad \|g_i\|\le 1,\qquad \frac1m\sum_{i\in J}g_i g_i^\top\succeq \frac1{2r}I_E$.
Thus $(g_i)_{i\in J}$ is a centred $\frac1{2r}$-spread family in $E$.
\item For nonnegative weights $a_i$, at least one positive,
\[
  \sum_i a_i g_i=0
  \quad\Longleftrightarrow\quad
  \sum_i (a_i/q_i)p_i=\left(\sum_i a_i/q_i\right)c.
\]
\end{enumerate}
\end{lemma}

Part (i) gives the hypotheses of the balancing lemma (\cref{lem:balance}), and part (ii) converts back.
Positive weights $a_i$ that cancel the $g_i$ of a block give $c$ as a convex combination of the $p_i$ of that block, with coefficients proportional to $a_i/q_i$.
It therefore suffices to balance the projected vectors.

\noindent\textbf{Balancing a sample.} Give every sampled vector weight one. The sum $s$ of the sample is small, and the weights must cancel it exactly.
Correcting each vector against the whole sum, $a_i=1-Y_i^\top\Gamma^{-1}s$ with $\Gamma=\sum_j Y_jY_j^\top$, also cancels exactly, but then the correction of $Y_i$ depends on $Y_i$ and on all other vectors, and the Cauchy--Schwarz bound can require a sample of size about $R^2$.
We split the sample in two by fair coins and ask each half to cancel the sum of the other.
Given one half, the sum of the other half is a sum of independent centred vectors, which concentrates, so a sample of size $O(R\log(2R))$ suffices.

\begin{figure}[t]
\centering
\fbox{\begin{minipage}{0.94\linewidth}
\textsc{Balance}$(Y_1,\ldots,Y_k)$ \hfill \emph{vectors in $\R^s$}
\begin{enumerate}
\item Flip an independent fair coin for each $i\in[k]$. Let $H$ be the indices with heads and $H'$ those with tails.
\item Compute $\Gamma_H=\sum_{i\in H}Y_iY_i^\top$, $s_H=\sum_{i\in H}Y_i$, and likewise $\Gamma_{H'}$, $s_{H'}$. If $\Gamma_H$ or $\Gamma_{H'}$ is singular, return \textsc{fail}.
\item Set
\begin{equation}\label{eq:balance-weights}
a_i=1-Y_i^\top\Gamma_H^{-1}s_{H'}\quad(i\in H),
\qquad
a_i=1-Y_i^\top\Gamma_{H'}^{-1}s_H\quad(i\in H').
\end{equation}
\item If some $a_i\notin[\frac12,\frac32]$, return \textsc{fail}. Otherwise return $(a_1,\dots,a_k)$.
\end{enumerate}
\end{minipage}}
\caption{Balancing a sample. Each half of the sample cancels the sum of the other half. It uses one linear solve per half, $O(ks^2+s^3)$ arithmetic operations.}
\label{alg:balance}
\end{figure}

Once the vectors are centred and spread in every direction, a random sample of them can be cancelled with weights close to one.

\begin{lemma}[Balancing independent vectors]\label{lem:balance}
Let $Y_1,\ldots,Y_k\in\R^s$ ($s\ge1$) be a centred $R^{-1}$-spread family of independent random vectors (\cref{def:spread}):
\[
  \mathbb E Y_i=0,\qquad
  \|Y_i\|\le1,\qquad
  \Sigma:=\frac1k\sum_{i=1}^k\mathbb E(Y_iY_i^\top)\succeq R^{-1}I_s.
\]
Whenever \textsc{Balance} (\cref{alg:balance}) returns weights, they satisfy $\sum_i a_iY_i=0$ and $a_i\in[\frac12,\frac32]$.
If $k\ge CR\log(2R)$ with $C=2000$, then \textsc{Balance} returns weights with probability at least $1/2$.
\end{lemma}

\noindent\textbf{Disjoint supports.} An independent sample may repeat an index. Repetitions within a part are harmless because their weights add.
To keep parts disjoint, each part draws its sample inside its own random block by relabelling uniform labels (\textsc{SampleInBlock}, \cref{alg:sample-block} in \cref{sec:tverberg-proofs}).
We now combine the three steps into one algorithm.

\begin{figure}[t]
\centering
\fbox{\begin{minipage}{0.94\linewidth}
\textsc{TverbergPartition}$(P)$
\begin{enumerate}
\item Run \textsc{CertifiedCenterpoint}$(P;\,(2n)^{-1})$ (\cref{alg:main}), as in \cref{thm:intro-center}(a). Retain $c$, the certificate $(B,G,J)$, and the lengths $q_i$ computed in that call. Set $V=\operatorname{span}(B)$, $r=\dim V$, and $m=|J|$.
\item If $r=1$, return the parts $\{i\}$, $i\in J$, each with coefficient $1$, and add every $i\notin J$ to some part with coefficient $0$, as evenly as possible.
\item Set $k=\lceil 2Cr\log(4r)\rceil$, with $C$ the constant of \cref{lem:balance}. If $m<k$, return the single part $[n]$ with the coefficients of \eqref{eq:center} and coefficient $0$ for every $i\notin J$.
\item Fix a linear map $\Lambda:V\to\R^{r-1}$ with kernel $\operatorname{span}\{(c,1)\}$ and put $h_i=\Lambda(v_i/q_i)$ for $i\in J$.
\item Repeat the following round. Permute $J$ uniformly at random and cut it into $t=\lfloor m/k\rfloor$ consecutive blocks $B_1,\ldots,B_t$ of size $k$. For each block, set $T\leftarrow\textsc{SampleInBlock}(B_j;\,m)$ and $a\leftarrow\textsc{Balance}(h_{T_1},\ldots,h_{T_k})$. Call the block good if \textsc{Balance} returns weights. Stop when at least $t/4$ blocks are good.
\item For each good block, give index $i$ the coefficient $\theta_i\propto q_i^{-1}\sum_{\ell:T_\ell=i} a_\ell$, normalized to sum to $1$. Indices of the block with no draws get $\theta_i=0$.
\item Add all other indices (bad blocks, leftover indices of $J$, and $i\notin J$) to the good blocks with coefficient $0$, as evenly as possible. Return the good blocks as parts, with their coefficients.
\end{enumerate}
\end{minipage}}
\caption{Tverberg partition through the centre $c$ of \cref{thm:intro-center}(a).}
\label{alg:tverberg}
\end{figure}

\textsc{TverbergPartition} proves \cref{thm:intro-tverberg}. Its parts have size $O(d\log(2d))$, and it performs $T_F(n,D,(2n)^{-1})+O(nD^2+D^3)$ arithmetic operations in expectation.

\begin{proof}[Proof idea for \cref{thm:intro-tverberg}]
By \cref{lem:projected}(ii), the weights of a good block give $c$ as a convex combination of the points of that block, and the blocks are disjoint.
\textsc{SampleInBlock} turns a uniformly random ordered block into $k$ independent uniform draws from $J$, whose projected vectors form a centred $\frac1{2r}$-spread family by \cref{lem:projected}(i).
Thus each block is good with probability at least $1/2$ by \cref{lem:balance}, and Markov's inequality gives $t/4$ good blocks within three rounds in expectation.
Since $m\ge nr/D$ and $k=\Theta(r\log(2r))$, there are $\Omega(n/(D\log(2D)))$ parts.
The full proof is in \cref{sec:tverberg-proofs}.
\end{proof}

The work lies in showing that a random block of size $O(d\log(2d))$ contains $c$ in its convex hull with constant probability.
The transform preserves this property by \cref{lem:projected}(ii).
After the transform the projected vectors are centred and spread in every direction, so a second-moment argument (\cref{lem:balance}) controls a block, and the transfer lemma reads the result back on the original points.

\section{Colorful Carath\'eodory}\label{sec:tc-colorful}

Let $F_1,\ldots,F_{k_0}\subset\R^d$ be finite, with $0\in\conv F_i$ for each $i$.
A colorful choice takes one point from each class and contains the origin in its convex hull. B\'ar\'any's theorem guarantees one when $k_0=d+1$~\cite{Barany82}.
\textsc{ColorfulChoice} (\cref{alg:colorful} in \cref{sec:colorful-proofs}) finds one when $k_0\ge C_1d\log(2d)$ with $C_1=8000$, which proves \cref{thm:intro-colorful}. Here $N$ is the number of points and $\Lambda$ is the condition number defined in \cref{sec:colorful-proofs}.

As in \cref{sec:tc-tverberg}, the algorithm makes random choices, here one random point per color, and the proof that they work is the balancing lemma (\cref{lem:balance}), applied verbatim.
The pull-back is again the transfer lemma. What differs is the transform that makes the balancing lemma applicable.
For Tverberg partitions the whole set had to be spread around one centre, and the Forster decomposition with a projection gives this.
Here every color must be centred on its own while the colors together are spread. Rescaling the points of a color by different factors can move the mean of that color away from the origin.
We therefore use a color-respecting normalization and draw with probabilities proportional to the transformed lengths, which keeps every color centred.
The target is already the origin.

\begin{proof}[Proof idea for \cref{thm:intro-colorful}]
\textsc{colorfulChoice} first keeps a set of colors such that every subset of the retained colors spans at least its proportional share of the dimensions, and passes to their span.
The normalization then iterates a linear map until one random point per color, drawn with probability proportional to its transformed length and rescaled to unit length, gives a centred $\frac1{2r}$-spread family of independent vectors.
A log-determinant potential bounds the number of iterations by $O(r\log\Lambda)$.
At least $C_1r\log(2d)$ colors survive, so the balancing lemma (\cref{lem:balance}) succeeds with probability at least $1/2$, and the transfer lemma turns its weights into convex coefficients for the origin.
The full proof is in \cref{sec:colorful-proofs}.
\end{proof}

For the second claim, apply the first to $O(\log(2d))$ labelled copies of each of the $d+1$ classes and reduce the support by Carath\'eodory's elimination (\cref{sec:colorful-proofs}).
The resulting support uses at most $O(\log(2d))$ points from any one original class.

\section*{AI Statement}
ChatGPT (OpenAI) and Claude (Anthropic) were used substantially in the development of this work, 
including exploration and derivation of the bounds for centerpoints, Tverberg partitions and colorful choices, as well as 
in preparation and revision of the manuscript and its proofs. 
The authors are responsible for independently verifying all results, claims, references, and 
the originality and integrity of the submission.

\bibliography{centerpoint_refs}

\begin{thebibliography}{10}

\bibitem{AKS20}
Shiri Artstein-Avidan, Haim Kaplan, and Micha Sharir.
\newblock On radial isotropic position: Theory and algorithms, 2020.
\newblock \href {https://arxiv.org/abs/2005.04918} {\path{arXiv:2005.04918}},
  \href {https://doi.org/10.48550/arXiv.2005.04918}
  {\path{doi:10.48550/arXiv.2005.04918}}.

\bibitem{Barany82}
Imre B{\'a}r{\'a}ny.
\newblock A generalization of {Carath{\'e}odory}'s theorem.
\newblock {\em Discrete Mathematics}, 40(2--3):141--152, 1982.
\newblock \href {https://doi.org/10.1016/0012-365X(82)90115-7}
  {\path{doi:10.1016/0012-365X(82)90115-7}}.

\bibitem{Barthe98}
Franck Barthe.
\newblock On a reverse form of the {Brascamp--Lieb} inequality.
\newblock {\em Inventiones Mathematicae}, 134(2):335--361, 1998.
\newblock \href {https://doi.org/10.1007/s002220050267}
  {\path{doi:10.1007/s002220050267}}.

\bibitem{Caratheodory07}
Constantin Carath{\'e}odory.
\newblock {\"U}ber den variabilit{\"a}tsbereich der koeffizienten von
  potenzreihen, die gegebene werte nicht annehmen.
\newblock {\em Mathematische Annalen}, 64(1):95--115, 1907.
\newblock \href {https://doi.org/10.1007/BF01449883}
  {\path{doi:10.1007/BF01449883}}.

\bibitem{Chan04}
Timothy~M. Chan.
\newblock An optimal randomized algorithm for maximum {Tukey} depth.
\newblock In {\em Proc. 15th ACM-SIAM Symposium on Discrete Algorithms (SODA)},
  pages 430--436, 2004.
\newblock \href {https://doi.org/10.1145/982792.982853}
  {\path{doi:10.1145/982792.982853}}.

\bibitem{CHJ22}
Timothy~M. Chan, Sariel Har-Peled, and Mitchell Jones.
\newblock Optimal algorithms for geometric centers and depth.
\newblock {\em SIAM Journal on Computing}, 51(3):627--663, 2022.
\newblock \href {https://doi.org/10.1137/21M1423324}
  {\path{doi:10.1137/21M1423324}}.

\bibitem{Cherapanamjeri24}
Yeshwanth Cherapanamjeri.
\newblock Computing approximate centerpoints in polynomial time.
\newblock In {\em Proc. 65th IEEE Symposium on Foundations of Computer Science
  (FOCS)}, pages 1654--1668, 2024.
\newblock \href {https://doi.org/10.1109/FOCS61266.2024.00104}
  {\path{doi:10.1109/FOCS61266.2024.00104}}.

\bibitem{ChoudharyMulzer22}
Aruni Choudhary and Wolfgang Mulzer.
\newblock No-dimensional {T}verberg theorems and algorithms.
\newblock {\em Discrete \& Computational Geometry}, 68(4):964--996, 2022.
\newblock Preliminary version in Proc.\ 36th SoCG, 2020. arXiv:1907.04284.
\newblock \href {https://doi.org/10.1007/s00454-022-00380-1}
  {\path{doi:10.1007/s00454-022-00380-1}}.

\bibitem{CEMST96}
Kenneth~L. Clarkson, David Eppstein, Gary~L. Miller, Carl Sturtivant, and
  Shang-Hua Teng.
\newblock Approximating center points with iterative {Radon} points.
\newblock {\em International Journal of Computational Geometry and
  Applications}, 6(3):357--377, 1996.
\newblock \href {https://doi.org/10.1142/S021819599600023X}
  {\path{doi:10.1142/S021819599600023X}}.

\bibitem{DR24}
Daniel Dadush and Akshay Ramachandran.
\newblock Strongly polynomial frame scaling to high precision.
\newblock In {\em Proc. 35th ACM-SIAM Symposium on Discrete Algorithms (SODA)},
  pages 962--981, 2024.
\newblock \href {https://doi.org/10.1137/1.9781611977912.36}
  {\path{doi:10.1137/1.9781611977912.36}}.

\bibitem{DKT21}
Ilias Diakonikolas, Daniel~M. Kane, and Christos Tzamos.
\newblock Forster decomposition and learning halfspaces with noise.
\newblock In {\em Advances in Neural Information Processing Systems 34
  (NeurIPS)}, pages 7732--7744, 2021.

\bibitem{DTK22}
Ilias Diakonikolas, Christos Tzamos, and Daniel~M. Kane.
\newblock A strongly polynomial algorithm for approximate {Forster} transforms
  and its application to halfspace learning.
\newblock In {\em Proc. 55th ACM Symposium on Theory of Computing (STOC)},
  pages 1741--1754, 2023.
\newblock Proposition numbers refer to arXiv:2212.03008v1.
\newblock \href {https://doi.org/10.1145/3564246.3585191}
  {\path{doi:10.1145/3564246.3585191}}.

\bibitem{DuttaPisula26}
Kunal Dutta and Karol Pisula.
\newblock Near-optimal centerpoints in polynomial time in the ambient
  dimension.
\newblock In {\em Proc. 37th ACM-SIAM Symposium on Discrete Algorithms (SODA)},
  pages 297--313, 2026.
\newblock \href {https://doi.org/10.1137/1.9781611978971.13}
  {\path{doi:10.1137/1.9781611978971.13}}.

\bibitem{DuttaPisulaPreprint}
Kunal Dutta and Karol Pisula.
\newblock Near-optimal centerpoints in polynomial time in the ambient
  dimension.
\newblock arXiv preprint, 2026.
\newblock \href {https://arxiv.org/abs/2611.24780} {\path{arXiv:2611.24780}},
  \href {https://doi.org/10.48550/arXiv.2611.24780}
  {\path{doi:10.48550/arXiv.2611.24780}}.

\bibitem{Forster02}
J{\"u}rgen Forster.
\newblock A linear lower bound on the unbounded error probabilistic
  communication complexity.
\newblock {\em Journal of Computer and System Sciences}, 65(4):612--625, 2002.
\newblock \href {https://doi.org/10.1016/S0022-0000(02)00019-3}
  {\path{doi:10.1016/S0022-0000(02)00019-3}}.

\bibitem{HarPeledJones21}
Sariel Har-Peled and Mitchell Jones.
\newblock Journey to the center of the point set.
\newblock {\em ACM Transactions on Algorithms}, 17(1):9:1--9:21, 2021.
\newblock Preliminary version in Proc. 35th SoCG, LIPIcs 129, 41:1--41:14,
  2019, \url{https://doi.org/10.4230/LIPIcs.SoCG.2019.41}.
\newblock \href {https://doi.org/10.1145/3431285} {\path{doi:10.1145/3431285}}.

\bibitem{HarPeledSharir11}
Sariel Har-Peled and Micha Sharir.
\newblock Relative {$(p,\varepsilon)$}-approximations in geometry.
\newblock {\em Discrete \& Computational Geometry}, 45(3):462--496, 2011.
\newblock \href {https://doi.org/10.1007/s00454-010-9248-1}
  {\path{doi:10.1007/s00454-010-9248-1}}.

\bibitem{HarPeledZhou21}
Sariel Har-Peled and Timothy Zhou.
\newblock Improved approximation algorithms for {Tverberg} partitions.
\newblock In {\em Proc. 29th European Symposium on Algorithms (ESA)}, volume
  204 of {\em LIPIcs}, pages 51:1--51:15, 2021.
\newblock \href {https://doi.org/10.4230/LIPIcs.ESA.2021.51}
  {\path{doi:10.4230/LIPIcs.ESA.2021.51}}.

\bibitem{HardtMoitra13}
Moritz Hardt and Ankur Moitra.
\newblock Algorithms and hardness for robust subspace recovery.
\newblock In {\em Proc. 26th Conference on Learning Theory (COLT)}, volume~30
  of {\em Proceedings of Machine Learning Research}, pages 354--375, 2013.

\bibitem{JadhavMukhopadhyay94}
Shreesh Jadhav and Asish Mukhopadhyay.
\newblock Computing a centerpoint of a finite planar set of points in linear
  time.
\newblock {\em Discrete \& Computational Geometry}, 12(3):291--312, 1994.
\newblock \href {https://doi.org/10.1007/BF02574382}
  {\path{doi:10.1007/BF02574382}}.

\bibitem{JLT25}
Arun Jambulapati, Jonathan Li, and Kevin Tian.
\newblock Radial isotropic position via an implicit {Newton}'s method.
\newblock In {\em Proc. 66th IEEE Symposium on Foundations of Computer Science
  (FOCS)}, pages 2054--2087, 2025.
\newblock \href {https://doi.org/10.1109/FOCS63196.2025.00110}
  {\path{doi:10.1109/FOCS63196.2025.00110}}.

\bibitem{LLS01}
Yi~Li, Philip~M. Long, and Aravind Srinivasan.
\newblock Improved bounds on the sample complexity of learning.
\newblock {\em Journal of Computer and System Sciences}, 62(3):516--527, 2001.
\newblock \href {https://doi.org/10.1006/jcss.2000.1741}
  {\path{doi:10.1006/jcss.2000.1741}}.

\bibitem{DBLP:journals/simods/LoeraH20}
Jes{\'{u}}s A.~De Loera and Thomas~A. Hogan.
\newblock {Stochastic Tverberg Theorems With Applications in Multiclass
  Logistic Regression, Separability, and Centerpoints of Data}.
\newblock {\em {SIAM} J. Math. Data Sci.}, 2(4):1151--1166, 2020.
\newblock \href {https://doi.org/10.1137/19M1277102}
  {\path{doi:10.1137/19M1277102}}.

\bibitem{DBLP:journals/dcg/LoeraHOY21}
Jes{\'{u}}s A.~De Loera, Thomas~A. Hogan, Deborah Oliveros, and Dominic Yang.
\newblock {Tverberg-Type Theorems with Altered Intersection Patterns (Nerves)}.
\newblock {\em Discret. Comput. Geom.}, 65(3):916--937, 2021.
\newblock URL: \url{https://doi.org/10.1007/s00454-020-00241-9}, \href
  {https://doi.org/10.1007/S00454-020-00241-9}
  {\path{doi:10.1007/S00454-020-00241-9}}.

\bibitem{Matousek02}
Ji{\v r}{\'i} Matou{\v s}ek.
\newblock {\em Lectures on Discrete Geometry}, volume 212 of {\em Graduate
  Texts in Mathematics}.
\newblock Springer, 2002.
\newblock \href {https://doi.org/10.1007/978-1-4613-0039-7}
  {\path{doi:10.1007/978-1-4613-0039-7}}.

\bibitem{MMSS17}
Fr{\'e}d{\'e}ric Meunier, Wolfgang Mulzer, Pauline Sarrabezolles, and Yannik
  Stein.
\newblock The rainbow at the end of the line: A {PPAD} formulation of the
  colorful {C}arath{\'e}odory theorem with applications.
\newblock In {\em Proc.\ 28th ACM-SIAM Symposium on Discrete Algorithms
  (SODA)}, pages 1342--1351, 2017.
\newblock \href {https://doi.org/10.1137/1.9781611974782.87}
  {\path{doi:10.1137/1.9781611974782.87}}.

\bibitem{MillerSheehy10}
Gary~L. Miller and Donald~R. Sheehy.
\newblock Approximate centerpoints with proofs.
\newblock {\em Computational Geometry: Theory and Applications},
  43(8):647--654, 2010.
\newblock Preliminary version in Proc. 25th SoCG, 2009.
\newblock \href {https://doi.org/10.1016/j.comgeo.2010.04.006}
  {\path{doi:10.1016/j.comgeo.2010.04.006}}.

\bibitem{MulzerStein18}
Wolfgang Mulzer and Yannik Stein.
\newblock Computational aspects of the colorful {Carath{\'e}odory} theorem.
\newblock {\em Discrete \& Computational Geometry}, 60(3):720--755, 2018.
\newblock Preliminary version in Proc. 31st SoCG, 2015.
\newblock \href {https://doi.org/10.1007/s00454-018-9979-y}
  {\path{doi:10.1007/s00454-018-9979-y}}.

\bibitem{MulzerWerner13}
Wolfgang Mulzer and Daniel Werner.
\newblock Approximating {Tverberg} points in linear time for any fixed
  dimension.
\newblock {\em Discrete \& Computational Geometry}, 50(2):520--535, 2013.
\newblock Preliminary version in Proc. 28th SoCG, 2012.
\newblock \href {https://doi.org/10.1007/s00454-013-9528-7}
  {\path{doi:10.1007/s00454-013-9528-7}}.

\bibitem{Rado46}
Richard Rado.
\newblock A theorem on general measure.
\newblock {\em Journal of the London Mathematical Society}, s1-21(4):291--300,
  1946.
\newblock \href {https://doi.org/10.1112/jlms/s1-21.4.291}
  {\path{doi:10.1112/jlms/s1-21.4.291}}.

\bibitem{Sarkaria92}
K.~S. Sarkaria.
\newblock {Tverberg}'s theorem via number fields.
\newblock {\em Israel Journal of Mathematics}, 79(2--3):317--320, 1992.
\newblock \href {https://doi.org/10.1007/BF02808223}
  {\path{doi:10.1007/BF02808223}}.

\bibitem{Schrijver00}
Alexander Schrijver.
\newblock A combinatorial algorithm minimizing submodular functions in strongly
  polynomial time.
\newblock {\em Journal of Combinatorial Theory, Series B}, 80(2):346--355,
  2000.
\newblock \href {https://doi.org/10.1006/jctb.2000.1989}
  {\path{doi:10.1006/jctb.2000.1989}}.

\bibitem{Teng91}
Shang-Hua Teng.
\newblock {\em Points, Spheres, and Separators: A Unified Geometric Approach to
  Graph Partitioning}.
\newblock PhD thesis, Carnegie Mellon University, 1991.

\bibitem{Tropp12}
Joel~A. Tropp.
\newblock User-friendly tail bounds for sums of random matrices.
\newblock {\em Foundations of Computational Mathematics}, 12(4):389--434, 2012.
\newblock \href {https://doi.org/10.1007/s10208-011-9099-z}
  {\path{doi:10.1007/s10208-011-9099-z}}.

\bibitem{Tverberg66}
Helge Tverberg.
\newblock A generalization of {Radon}'s theorem.
\newblock {\em Journal of the London Mathematical Society}, s1-41(1):123--128,
  1966.
\newblock \href {https://doi.org/10.1112/jlms/s1-41.1.123}
  {\path{doi:10.1112/jlms/s1-41.1.123}}.

\bibitem{Tyler87}
David~E. Tyler.
\newblock A distribution-free {M}-estimator of multivariate scatter.
\newblock {\em The Annals of Statistics}, 15(1):234--251, 1987.
\newblock \href {https://doi.org/10.1214/aos/1176350263}
  {\path{doi:10.1214/aos/1176350263}}.

\end{thebibliography}

\appendix
\section{Checking the proof of depth}\label{sec:verify}

Since testing depth is coNP-hard (\cref{sec:intro}), a returned point is useful only together with a proof of its depth. The triple $\mathcal C=(B,G,J)$ is such a proof, and the verifier checks it without trusting the routine that produced it. Given $P$, $c$ and $\mathcal C$, it checks: (i) $B\in\R^{D\times r}$ has rank $r\ge1$, and $G\in\R^{r\times r}$ is symmetric positive definite; (ii) $J=\{i:v_i\in\operatorname{span}(B)\}$ and $|J|D\ge nr$; it then computes $x_i$ with $v_i=Bx_i$ and $q_i=(x_i^\top G^{-1}x_i)^{1/2}$ for $i\in J$, and checks (iii) $M-\gamma G\succeq0$ for $M=\frac1m\sum_{i\in J}x_ix_i^\top/q_i^2$, and (iv) that $c$ is given by \eqref{eq:center}. Any other Forster solver can therefore be used in step~2 (\cref{rem:TF}). By \cref{lem:cost}, the checks take $O(nd^2+d^3)$ arithmetic operations, including $m$ square roots.

\begin{lemma}[Soundness]\label{lem:sound}
If the verifier accepts $(c,\mathcal C)$ with threshold $\gamma$, then $c\in\conv(P)$ and $\depth_P(c)\ge m\gamma/2\ge n\gamma r/(2D)$. With $\gamma=(1-\eta)/r$ this is at least $(1-\eta)\,n/(2D)$, and with the default at least $n/(4D)$.
\end{lemma}
\begin{proof}
Let $A:V\to\R^r$, $A(Bx)=G^{-1/2}x$, which is an isomorphism by check~(i). Then $\|Av_i\|=q_i$, so the $y_i=Av_i/q_i$ are unit vectors, and $S=\frac1m\sum_{i\in J}y_iy_i^\top=G^{-1/2}MG^{-1/2}$. By congruence with $G^{1/2}$, check~(iii) is equivalent to $S\succeq\gamma I_r$. So \cref{prop:weighted-mean} applies, and check~(ii) gives $m\ge nr/D$. The point $c$ is a convex combination of the $p_i$ with positive coefficients.
\end{proof}

Conversely, honest outputs are accepted.

\begin{lemma}[Completeness]\label{lem:complete}
The output of \cref{alg:main} passes the verifier with $\gamma=(1-\eta)/r$.
\end{lemma}
\begin{proof}
Checks (i) and (iv) hold by construction, and property~1 of \cref{lem:decomp} gives check~(ii). Property~2 with $\omega_i=1$ states $S\succeq\frac{1-\eta}{r}I_r$, which is check~(iii) by the congruence in the proof of \cref{lem:sound}.
\end{proof}

\section{Weighted points and probability measures}\label{sec:weighted}

Let $\omega_i>0$ be weights on the points $p_i$ and $\omega(H)=\sum_{i:\,p_i\in H}\omega_i$. The \emph{weighted depth} of $c$ is $\min\omega(H)$ over closed halfspaces $H\ni c$, and for a Borel probability measure $\mu$ on $\R^d$ the \emph{$\mu$-depth} of $c$ is $\inf\mu(H)$ over the same halfspaces; the centerpoint theorem gives a point of $\mu$-depth at least $1/(d+1)$~\cite{Rado46}.

\begin{theorem}[Weighted points]\label{thm:weighted}
Let $\omega_1,\dots,\omega_n>0$ and $\eta\in(0,1)$. Run \cref{alg:main} with the weights $\omega_i$ in step~2 and output the point $c$ of \eqref{eq:center} with these weights and the same $q_i$. Then, deterministically, $c\in\conv(P)$ has weighted depth at least $(1-\eta)\,\omega(\R^d)/(2(d+1))$, with a proof of depth checked as in \cref{sec:verify} with weighted sums, using $T_F(n,d+1,\eta)+O(nd^2+d^3)$ arithmetic operations.
\end{theorem}
\begin{proof}
By \cref{lem:decomp}, $\Omega\ge\frac rD\,\omega(\R^d)$ and $\frac1\Omega\sum_{i\in J}\omega_iy_iy_i^\top\succeq\frac{1-\eta}{r}I_r$, where $y_i=f_A(v_i)$ are unit vectors. \Cref{prop:weighted-mean} gives weighted depth at least $\frac{1-\eta}{2r}\Omega\ge(1-\eta)\,\omega(\R^d)/(2D)$. The verifier checks $\sum_{i\in J}\omega_i\ge\frac rD\sum_i\omega_i$ and $\frac1\Omega\sum_{i\in J}\omega_ix_ix_i^\top/q_i^2\succeq\gamma G$ in place of checks (ii) and (iii).
\end{proof}

For general measures we sample.

\begin{theorem}[Probability measures]\label{thm:measure}
Let $\mu$ be a Borel probability measure on $\R^d$ from which we can draw independent samples, each given exactly. Let $\delta\in(0,1)$. Draw $M=O(D^2\log(2D)+D\log(1/\delta))$ points and run \textsc{CertifiedCenterpoint} with $\eta=1/2$ on the resulting multiset. With probability at least $1-\delta$, the output $c$ satisfies $\mu(H)\ge1/(6(d+1))$ for every closed halfspace $H\ni c$.
\end{theorem}
\begin{proof}
The sample bound of Li, Long and Srinivasan~\cite{LLS01} holds for independent samples from an arbitrary probability distribution. Thus \cref{thm:relative-approx} applies to $\mu$ and closed halfspaces. Set $\rho=1/(6D)$ and $\tau=1/2$. For the stated $M$, the sample is a relative $(\rho,\tau)$-approximation with probability at least $1-\delta$. By \cref{lem:correct}, the sample depth is at least $M/(4D)$, and $1/(4D)=(1+\tau)\rho$. The claim follows from \cref{lem:relative-depth}.
\end{proof}

A weighted point set is the special case in which $\mu$ puts mass $\omega_i/\omega(\R^d)$ on each $p_i$, so \cref{thm:measure} also gives weighted $1/(6(d+1))$-centerpoints in work polynomial in $d$, given the ability to sample $p_i$ with probability proportional to $\omega_i$.

\section{Computing the Forster decomposition}\label{sec:decomp-proof}

We prove \cref{lem:decomp}. In the terms of~\cite{DR24}, the vectors $z_j^{1/2}G^{-1/2}u_j$ of \cref{thm:dr} have frame operator exactly $I_r$ and squared norms $\tau_j$. In exact real arithmetic we omit the bit-length regularization of~\cite[\S\S 4--5 and~7]{DR24}. Their convergence argument bounds the decrease of the leverage-score error before this step. If some marginal $a_i>1$, return the singleton $T=\{i\}$ as an infeasibility certificate before running the iteration.

\begin{proof}
Start with $V=\operatorname{span}\{v_1,\dots,v_n\}$. In each round let $r=\dim V$, $J=\{i:v_i\in V\}$, $m=|J|$ and $\Omega=\sum_{i\in J}\omega_i$, choose a basis $B$ of $V$ among the $v_i$, and write $v_i=Bx_i$ for $i\in J$. Call \cref{thm:dr} on the frame $U=(x_i)_{i\in J}$, which has rank $r$, with marginals $a_i=r\omega_i/\Omega$, which sum to $r$, and precision $\eta/m$.

If it returns $T$ with $\sum_{i\in T}a_i>\operatorname{rank}(x_i:i\in T)=:r'$, replace $V$ by $\operatorname{span}\{v_i:i\in T\}$. Its dimension $r'$ is smaller than $\sum_{i\in T}a_i\le r$, and the new index set $J'\supseteq T$ has weight $\sum_{i\in J'}\omega_i\ge\frac\Omega r\sum_{i\in T}a_i>\frac\Omega r\,r'$. So the weight per dimension never decreases; it starts at least $\sum_i\omega_i/D$, which gives property~1, and there are at most $D$ rounds. (If $r=1$, then every nonempty $T$ has rank $1\ge\sum_{i\in T}a_i$, so the call cannot return $T$.)

If it returns $z$, put $G=U\operatorname{diag}(z)U^\top$, which is positive definite because $U$ has rank $r$, and $f_i=f_A(v_i)=G^{-1/2}x_i/\|G^{-1/2}x_i\|$. The leverage scores are $\tau_i=z_ix_i^\top G^{-1}x_i=z_i\|G^{-1/2}x_i\|^2$, so
\[
  \sum_{i\in J}\tau_if_if_i^\top=G^{-1/2}\Bigl(\sum_{i\in J}z_ix_ix_i^\top\Bigr)G^{-1/2}=I_r .
\]
\Cref{thm:dr} gives $\|\tau-a\|_1\le\sqrt m\,\|\tau-a\|_2\le\eta/\sqrt m\le\eta$. Since $\|f_if_i^\top\|=1$, we get $\sum_{i\in J}a_if_if_i^\top=I_r-\sum_{i\in J}(\tau_i-a_i)f_if_i^\top\succeq(1-\eta)I_r$. Dividing by $r$ and using $a_i/r=\omega_i/\Omega$ gives property~2.
\end{proof}

\emph{Cost.} By the detailed form of \cref{thm:dr}~\cite[Theorem~2.4]{DR24}, one call with $m\le n$ vectors in dimension $r\le D$ takes $O(m^3\log(2m/\eps))$ iterations, each with $O(m\log(2m))$ comparisons, $O(mr^2\log(2m))$ multiplications, inversions and determinants of $r\times r$ matrices, and $O(1)$ Gram--Schmidt runs on $r\times m$ matrices. With schoolbook matrix arithmetic an iteration costs $O(mr^5\log(2m))$ operations, so with $\eps=\eta/m$ and at most $D$ calls,
\[
  T_F(n,D,\eta)=O\bigl(n^4D^6\log(2n)\,\log(2n/\eta)\bigr).
\]
The factor $n^4$ comes from the $O(m^3\log(2m/\eps))$ iterations of frame scaling and $d^6$ from schoolbook arithmetic with $r\times r$ matrices. Fast matrix multiplication lowers the exponent of $d$, any faster Forster solver can be used instead because correctness rests only on the proof of depth (\cref{rem:TF}), and sampling (\cref{sec:sampling}) removes the dependence on $n$.

\section{Proofs and remarks for centerpoints}\label{sec:centre-proofs}

This appendix proves the results of \cref{sec:algorithm,sec:sampling} and collects three remarks on the method.

\begin{proof}[Proof of \cref{lem:correct}]
Let $A(Bx)=G^{-1/2}x$. Then $\|Av_i\|=q_i$, so the $y_i=Av_i/q_i$ are unit vectors. By \cref{lem:decomp} with $\omega_i=1$, $S=\frac1m\sum_{i\in J}y_iy_i^\top\succeq\frac{1-\eta}{r}I_r$ and $m\ge nr/D$. \Cref{prop:weighted-mean} gives depth at least $m(1-\eta)/(2r)\ge(1-\eta)n/(2D)$, and $c$ is a convex combination of the $p_i$ with positive coefficients.
\end{proof}

\begin{proof}[Proof of \cref{lem:cost}]
Choose $r$ independent rows of $B$ and invert that $r\times r$ submatrix once, in $O(D^3)$ operations. Then the coordinates $x_i$ of each $v_i$, and the check $v_i\in V$, take $O(Dr)$ operations, $O(nD^2)$ in total. Inverting $G$ and testing it takes $O(r^3)$ operations, each $q_i$ takes $O(r^2)$, the verifier's matrix $M$ (\cref{sec:verify}) takes $O(mr^2)$, its positive-semidefiniteness test by Gaussian elimination $O(r^3)$, and $c$ takes $O(md)$.
\end{proof}

We first recall relative approximations, which \cref{sec:sampling} uses to run the algorithm on a random sample. Let $\mu_U(H)=\#_U(H)/|U|$ for a nonempty multiset $U$.

\begin{definition}[Relative approximation {\cite{HarPeledSharir11}}]\label{def:relative-approx}
Let $0<\rho,\tau<1$ and let $\mu$ be a probability measure on $\R^d$, for instance $\mu=\mu_P$. A multiset $S_0$ is a relative $(\rho,\tau)$-approximation of $\mu$ for halfspaces if, for every closed halfspace $H$,
\[
  |\mu_{S_0}(H)-\mu(H)|\le\tau\max\{\rho,\mu(H)\}.
\]
\end{definition}

\begin{theorem}[{\cite[Theorem~2.11(ii)]{HarPeledSharir11}, based on \cite{LLS01}}]\label{thm:relative-approx}
Let $(X,\mathcal R)$ be a range space of VC dimension $\delta_{\mathrm{VC}}$. A random sample of $X$ of size at least
\[
  \frac{C_0}{\tau^2\rho}\left(\delta_{\mathrm{VC}}\log\frac1\rho+\log\frac1\zeta\right),
\]
for an absolute constant $C_0$, is a relative $(\rho,\tau)$-approximation with probability at least $1-\zeta$.
\end{theorem}

Closed halfspaces in $\R^d$ have VC dimension $d+1=D$. We apply \cref{thm:relative-approx} to independent uniform draws with replacement, the sampling model of \cite{LLS01}.

\begin{lemma}[Depth survives sampling]\label{lem:relative-depth}
Let $\mu$ be a probability measure on $\R^d$ and $S_0$ a relative $(\rho,\tau)$-approximation of $\mu$. If $\mu_{S_0}(H)\ge(1+\tau)\rho$ for every closed halfspace $H\ni c$, then $\mu(H)\ge\rho$ for every closed halfspace $H\ni c$.
\end{lemma}

\begin{proof}
If some closed $H\ni c$ had $\mu(H)<\rho$, then
\[
  \mu_{S_0}(H)\le\mu(H)+\tau\max\{\rho,\mu(H)\}
  =\mu(H)+\tau\rho<(1+\tau)\rho.
\]
The approximation property holds for all halfspaces at once, so this applies although $c$ may depend on $S_0$.
\end{proof}

\begin{proof}[Proof of \cref{thm:intro-center}(b)]
The case $\delta=1$ is immediate. Otherwise set $\rho=1/((2+\eps)D)$ and $\tau=\eps/2$, so that $(1+\tau)\rho=1/(2D)$. By \cref{thm:relative-approx}, $M=O\bigl(\eps^{-2}(D^2\log(2D)+D\log(1/\delta))\bigr)$ independent uniform draws with replacement give a relative $(\rho,\tau)$-approximation $S_0$ of $\mu_P$ with probability at least $1-\delta$, for a sufficiently large absolute constant in the sample size. Apply \cref{thm:intro-center}(a) to $S_0$, using $\eta=(2M)^{-1}$, to obtain $\mu_{S_0}(H)\ge1/(2D)$ for every closed halfspace $H\ni c$. On the relative-approximation event, \cref{lem:relative-depth} gives $\mu_P(H)\ge\rho$ for every such $H$. The arithmetic cost is $T(M,d)=O(M^4d^6\log^2(2M))$, which is $\Ot(d^{14}\eps^{-8})$ for fixed $\delta$.
\end{proof}

\begin{remark}\label{rem:depth-certificate}
\Cref{prop:weighted-mean} uses no property of $A$ beyond invertibility on $V$ and no property of the $q_i$ beyond positivity. All its hypotheses can be checked exactly. The Forster decomposition enters only to make $\gamma$ large, about $1/r$, which is the largest possible value since $r\gamma\le\tr S\le1$. The identity $\sum_{i\in J}v_i/q_i=W(c,1)$ explains the choice of $c$: the lifted point $(c,1)$ is parallel to the weighted sum of the lifted inputs, so every hyperplane through $(c,1)$ and the origin splits the rescaled vectors $y_i$ into parts with equal total projection in absolute value.
\end{remark}

\begin{remark}[Other Forster solvers]\label{rem:TF}
Since correctness rests only on the proof of depth, any routine that returns a candidate $(B,G)$ can replace \cref{lem:decomp}. The verifier of \cref{sec:verify} rejects bad candidates. The randomized algorithm of Diakonikolas, Tzamos and Kane~\cite[Proposition~7.1]{DTK22} returns a Forster decomposition for uniform weights with high probability, using a number of iterations polynomial in $1/\eta$, about $n^5D^{11}/\eta^5$ as reported in \cite{DR24}, compared with $O(n^3\log(n/\eta))$ for frame scaling. Repeating it until the verifier accepts gives an algorithm that never returns an incorrect point. Faster solvers exist under extra assumptions~\cite{JLT25}.
\end{remark}

\begin{remark}[The limit of the method]\label{rem:limit}
The analysis gives a guarantee of at most $n/(2D)$ before integer rounding: $\gamma\le1/r$ since $r\gamma\le\tr S\le1$, \cref{lem:decomp} only guarantees $m\ge nr/D$, and \cref{lem:counting} is tight. The weighted-mean rule attains this bound for an admissible approximate transform. For $d=1$ take $P=(L,0,0,-L/2)$ and $A=I_2$. As $L\to\infty$, the normalized lifts tend to $(1,0)$, $(0,1)$, $(0,1)$ and $(-1,0)$, so $S\to\frac12 I_2$, and the hypotheses of \cref{prop:weighted-mean} hold with $\gamma=(1-\eta)/2$ for every fixed $\eta>0$ once $L$ is large. A short computation gives $c=\Theta(1/L^2)>0$, so the ray $[c,\infty)$ contains only the point $L$ and $\depth_P(c)=1=n/(2D)$, while the centerpoint theorem guarantees depth $2$. Improving the guarantee for this weighted-mean rule would require additional information about the transform.
\end{remark}

\section{Proofs for Tverberg partitions}\label{sec:tverberg-proofs}

\begin{proof}[Proof of \cref{lem:projected}]
Put $W=\sum_{i\in J}q_i^{-1}$. Since $v_i=(p_i,1)$ and $\sum_{i\in J}p_i/q_i=Wc$ by \eqref{eq:center}, linearity of $A$ gives $\sum_{i\in J}y_i=A\sum_{i\in J}v_i/q_i=WA(c,1)$.
(i) Hence $\sum_{i\in J}g_i=W\Pi A(c,1)=0$. Also $\|g_i\|\le\|y_i\|=1$, as $\Pi$ is an orthogonal projection. For a unit vector $u\in E$ we have $\Pi u=u$ and $\Pi^\top=\Pi$, so
\[
u^\top\biggl(\frac1m\sum_{i\in J}g_ig_i^\top\biggr)u
=\frac1m\sum_{i\in J}(u^\top y_i)^2
=u^\top Su\ge\frac1{2r}
\]
by \cref{lem:decomp}. (ii) The point $(c,1)$ lies in $V$, being a positive combination of the $v_i$. Since $\ker\Pi=\operatorname{span}\{A(c,1)\}$, $\sum_i a_i g_i=0$ holds exactly when $\sum_i a_i y_i\in\operatorname{span}\{A(c,1)\}$, which by the transfer lemma (\cref{lem:transfer}(b)) holds exactly when $\sum_i(a_i/q_i)p_i=\bigl(\sum_i a_i/q_i\bigr)c$.
\end{proof}

\begin{proof}[Proof of \cref{lem:balance}]
\emph{Balance.} When step~3 is reached, both Gram matrices are invertible, and by \eqref{eq:balance-weights}, $\sum_{i\in H}a_iY_i=s_H-\Gamma_H\Gamma_H^{-1}s_{H'}=s_H-s_{H'}$. Symmetrically, $\sum_{i\in H'}a_iY_i=s_{H'}-s_H$, and adding gives $\sum_i a_iY_i=0$.

\emph{Change of coordinates.} The weights do not change if every $Y_i$ is replaced by $LY_i$ for a common invertible matrix $L$, since $(LY_i)^\top(L\Gamma_H L^\top)^{-1}(Ls_{H'})=Y_i^\top\Gamma_H^{-1}s_{H'}$. We take $L=\Sigma^{-1/2}$, which makes the average second moment the identity, and keep the notation. Then $\sum_i\mathbb E(Y_iY_i^\top)=kI_s$, and $\|Y_i\|^2\le\lambda_{\max}(\Sigma^{-1})\le R$. Before this change, $s/R\le\tr\Sigma=\frac1k\sum_i\mathbb E\|Y_i\|^2\le1$, so $s\le R$.

\emph{Spread of a half.} Write $\Gamma_H=\sum_i\xi_iY_iY_i^\top$ with independent coins $\xi_i\in\{0,1\}$. The summands are independent and positive semidefinite, have norm at most $R$, and have expected sum $\frac{k}{2}I_s$. By the matrix Chernoff bound~\cite[Theorem~1.1]{Tropp12} with $\delta=1/2$,
\[
\Pr\{\lambda_{\min}(\Gamma_H)<k/4\}
\le s\bigl((2/e)^{1/2}\bigr)^{k/(2R)}
\le s e^{-k/(16R)},
\]
and likewise for $H'$.

\emph{One weight.} Fix the coins and $(Y_i)_{i\in H}$ with $\Gamma_H\succeq\frac{k}{4}I_s$. Fix $i\in H$ and let $w=\Gamma_H^{-1}Y_i$. The scalars $Z_j=w^\top Y_j$, $j\in H'$, are conditionally independent and centred. Since $\Gamma_H\succeq\frac{k}{4}I_s$ and $\|Y_i\|\le\sqrt R$, we have $\|w\|\le4\sqrt R/k$, so $|Z_j|\le4R/k$, and $\sum_{j\in H'}\mathbb E Z_j^2\le\sum_{j\in[k]}w^\top\mathbb E(Y_jY_j^\top)w=k\|w\|^2\le16R/k$, where the expectations in the upper bound use the original laws of the $Y_j$. Bernstein's inequality with $t=1/2$, variance $16R/k$ and range $4R/k$ gives
\[
\Pr\{|a_i-1|>1/2\}
=\Pr\biggl\{\biggl|\sum_{j\in H'} Z_j\biggr|>1/2\biggr\}
\le 2\exp\biggl(-\frac{1/8}{16R/k+2R/(3k)}\biggr)
\le 2e^{-k/(140R)}.
\]
The same holds for $i\in H'$ when conditioning on the other half.

\emph{Union bound.} Since $s\le R$, the failure probability is at most $2R e^{-k/(16R)}+2k e^{-k/(140R)}$. Both terms decrease in $k$ for $k\ge 140R$, which holds since $C\log 2\ge 140$. At $k=CR\log(2R)$ with $C=2000$ the sum is at most $2R(2R)^{-125}+4000R\log(2R)(2R)^{-14}$, which decreases in $R\ge1$ and is below $0.2$ at $R=1$.
\end{proof}

The algorithm \textsc{TverbergPartition} draws the sample of each block with the following routine.

\begin{figure}[t]
\centering
\fbox{\begin{minipage}{0.94\linewidth}
\textsc{SampleInBlock}$(B;\ m)$ \hfill \emph{$B=(b_1,\ldots,b_k)$ distinct indices from $J$, $|J|=m$}
\begin{enumerate}
\item Draw $k$ independent uniform labels $\ell_1,\ldots,\ell_k$ from $\{1,\ldots,m\}$.
\item Go through $\ell_1,\ldots,\ell_k$ in order and replace the $h$-th distinct label, at its first and every later occurrence, by $b_h$.
\item Return the resulting tuple $T=(T_1,\ldots,T_k)$.
\end{enumerate}
\end{minipage}}
\caption{Sampling inside a block. With an array indexed by label it takes $O(k)$ time per block.}
\label{alg:sample-block}
\end{figure}

\begin{proof}[Proof of \cref{thm:intro-tverberg}]
We prove correctness, the number and size of the parts, and the running time.

\emph{Correctness.} If $r=1$, then $V=\operatorname{span}\{(c,1)\}$, so $p_i=c$ for every $i\in J$, and each part $\{i\}$ represents $c$. If $m<k$, then the coefficients of \eqref{eq:center} represent $c$. Otherwise consider a good block with sample $T$ and weights $a$. The map $\Lambda$ and the map $v\mapsto\Pi Av$ send $V$ onto $(r-1)$-dimensional spaces and have the same kernel $\operatorname{span}\{(c,1)\}$, so $h_i=Lg_i$ for an invertible linear map $L$ between their images. By the invariance in the proof of \cref{lem:balance}, \textsc{Balance} returns the same weights on the $h_{T_\ell}$ as on the $g_{T_\ell}$. Hence $\sum_\ell a_\ell g_{T_\ell}=0$ with all $a_\ell>0$, and grouping repeated indices gives $\sum_{i\in B_j}\bigl(\sum_{\ell:T_\ell=i}a_\ell\bigr)g_i=0$. By \cref{lem:projected}(ii), the coefficients $\theta_i$ of step~6 represent $c$ as a convex combination of the points of the block. Adding points with coefficient~0 in step~7 preserves the convex combinations, and the blocks are disjoint, so the output is a partition of $P$ whose parts all contain $c$ in their convex hulls.

\emph{Each block is good with probability at least $1/2$.}
The equality pattern of $T$, meaning which positions contain the same index, is exactly the equality pattern of the $k$ independent labels in \cref{alg:sample-block}. Conditional on a pattern with $u$ distinct labels, the first $u$ entries of a uniformly random ordered block are a uniformly random ordered $u$-tuple of distinct indices in $J$, independent of the labels. Independent uniform draws from $J$ have this same pattern distribution and the same conditional distribution of their distinct indices in order of first occurrence. Thus $T$ has the law of $k$ independent uniform draws from $J$. Hence $g_{T_1},\ldots,g_{T_k}$ are independent random vectors in $E\cong\R^{r-1}$. Since $(g_i)_{i\in J}$ is a centred $1/(2r)$-spread family by \cref{lem:projected}(i), each draw has mean~0, norm at most~1, and second moment $\frac1m\sum_{i\in J}g_ig_i^\top\succeq I_E/(2r)$. The draws therefore satisfy \cref{lem:balance} with $s=r-1$, $R=2r$, and $k\ge CR\log(2R)$, so \textsc{Balance} returns weights with probability at least $1/2$.

\emph{Number of rounds.} Let $F$ be the number of bad blocks in a round. By the previous paragraph and linearity of expectation, $\mathbb EF\le t/2$, so Markov's inequality gives $\Pr\{F>3t/4\}\le(t/2)/(3t/4)=2/3$. A round therefore stops with probability at least $1/3$, and the expected number of rounds is at most~3.

\emph{Number of parts.} If $r=1$, then there are $m\ge n/D$ parts by the Forster decomposition lemma (\cref{lem:decomp}). If $m<k$, then $n\le Dm/r<Dk/r=O(D\log(2D))$, so one part is $\Omega(n/(D\log(2D)))$ parts. Otherwise there are at least $t/4$ parts, and
\[
\frac t4=\frac14\left\lfloor\frac{m}{k}\right\rfloor
\ge\frac{m}{8k}\ge\frac{nr}{8Dk}
=\Omega\biggl(\frac{n}{D\log(2D)}\biggr),
\]
using $m\ge k$, then $m\ge nr/D$ from \cref{lem:decomp}, and finally $k=\Theta(r\log(2r))$ and $r\le D$.

\emph{Size of the parts.} If $r=1$, then each part has at most $n/m+1\le D+1$ points. If $m<k$, then the single part has $n=O(D\log(2D))$ points. Otherwise each part consists of a block of size $k$ and at most $\lceil n/(t/4)\rceil\le8nk/m+1\le8Dk/r+1$ further points, so its size is $O(D\log(2D))$.

\emph{Running time.} Step~1 costs $T_F(n,D,(2n)^{-1})+O(nD^2+D^3)$ by \cref{lem:cost}. Steps~2 and~3 are linear. In step~4, choose $\Lambda$ once in $O(D^3)$ operations and apply it to the $m$ vectors in $O(nD^2)$ operations. In each round of step~5, \textsc{SampleInBlock} takes $O(k)$ per block with an array indexed by label and stamped by block number, and \textsc{Balance} takes $O(kr^2+r^3)=O(kr^2)$ since $k\ge r$. Over the $t\le m/k$ blocks this is $O(mr^2)=O(nD^2)$. With at most three rounds in expectation, step~5 costs $O(nD^2)$ in expectation. Steps~6 and~7 are linear, accumulating coefficients in one pass over the sampled indices and distributing the remaining points evenly.
\end{proof}
\section{Proofs for colorful Carath\'eodory}\label{sec:colorful-proofs}

We give \textsc{colorfulChoice} in full and prove \cref{thm:intro-colorful}, writing $k_0$ for its number of color classes.

Each class comes with a convex representation of~0, for instance from linear programming. Keep its positive coefficients $\lambda_{ij}$ and put $z_{ij}=\lambda_{ij}x_{ij}$ with $x_{ij}\in F_i$, so that $\sum_j z_{ij}=0$ for every~$i$. If a retained $x_{ij}$ equals~0, return it and any point from each other class with coefficient~0. Otherwise all $z_{ij}\ne0$. Given a positive definite $X$, take a factor $A$ with $X=A^\top A$, put $\rho_{ij}=\|Az_{ij}\|$ and $S_i=\sum_j\rho_{ij}$, and draw $J_i=j$ with probability $\rho_{ij}/S_i$, independently for each color. Let $Y_i=Az_{iJ_i}/\rho_{iJ_i}$. Then $\|Y_i\|=1$ and $\mathbb E Y_i=A\sum_j z_{ij}/S_i=0$, so every color is centred. Let $C(X)=\frac1k\sum_i\mathbb E(Y_iY_i^\top)$. The $Y_i$ form a centred $1/(2r)$-spread family exactly when $C(X)\succeq I_r/(2r)$. Since the retained vectors span $\R^r$, their images under the invertible factor $A$ span $\R^r$ as well. Each image has positive sampling probability in its class, so $C(X)$ is positive definite.

\begin{figure}[t]
\centering
\fbox{\begin{minipage}{0.94\linewidth}
\textsc{colorfulChoice}$(F_1,\ldots,F_{k_0})$ \hfill \emph{with the $z_{ij}=\lambda_{ij}x_{ij}$}
\begin{enumerate}
\item \emph{Restrict.} With $k$ the current number of colors and $r$ the rank of their vectors, let $f(T)$ be the rank of the vectors of a set $T$ of colors. While $\min_T\bigl(f(T)-\frac rk|T|\bigr)<0$, keep only the colors of a minimizer and pass to their span. Use orthonormal coordinates on the final span.
\item \emph{Normalize.} Start at $X=I_r$. While $C(X)\not\succeq I_r/(2r)$, replace $X$ by $A^\top(rC(X))^{-1}A$.
\item \emph{Balance.} Draw $J_1,\ldots,J_k$ and run \textsc{Balance}$(Y_1,\ldots,Y_k)$, until it returns weights $a$.
\item \emph{Pull back.} Return $x_{iJ_i}$ for each retained color, with coefficients proportional to $a_i\lambda_{iJ_i}/\rho_{iJ_i}$, and any point of each discarded color with coefficient~0.
\end{enumerate}
\end{minipage}}
\caption{colorful choice. Step~1 uses submodular minimization~\cite{Schrijver00} and step~3 uses \cref{alg:balance}.}
\label{alg:colorful}
\end{figure}

Step~1 handles the subspace obstruction to exact isotropy. Each color contributes trace $1/k$ to $C(X)$, and no linear map moves a group of colors out of its span. If $t$ colors span fewer than $rt/k$ dimensions, their contribution exceeds the share of those dimensions in $I_r/r$. This is the same obstruction that makes the Forster transform need the subspace step of \cref{lem:decomp}.

\begin{lemma}[Restricting the colors]\label{lem:restrict-colors}
Step~1 ends after at most $d$ rounds with $k$ colors spanning dimension $r\ge1$, such that $k/r\ge k_0/d$ and every $t$ retained colors span at least $rt/k$ dimensions.
\end{lemma}
\begin{proof}
If the minimum is negative at $T$, then $T\ne\varnothing$ and $0<f(T)<r|T|/k\le r$. Thus the dimension drops, so there are at most $d$ rounds, and the number of colors per dimension increases from its initial value, which is at least $k_0/d$. When the minimum is nonnegative, the second property is its definition.
\end{proof}

For the normalization, let $N_{\mathrm{ret}}$ be the number of retained vectors, $\delta>0$ the smallest $|\det Z|$ over bases $Z$ of $\R^r$ formed by retained vectors, and $\Lambda=N_{\mathrm{ret}}\max_{i,j}\|z_{ij}\|/\delta^{1/r}\ge N_{\mathrm{ret}}$. The value of $\Lambda$ is invariant under scaling all $z_{ij}$ by a common nonzero factor. Step~2 decreases the potential
\[
\Phi(X)=\frac1k\sum_i\log S_i-\frac1{2r}\log\det X.
\]

\begin{lemma}[Normalization]\label{lem:color-normalization}
Step~2 stops after at most $16r\log\Lambda$ updates, and then the $Y_i$ form a centred $1/(2r)$-spread family of independent random vectors.
\end{lemma}
\begin{proof}
\emph{$\Phi$ is bounded below.} Order the colors so that $S_1\le\cdots\le S_k$, and let $Z$ be the basis found by scanning their vectors in this order, so that $Z$ has $f_i-f_{i-1}$ columns from color $i$, where $f_i$ is the rank of the first $i$ colors and $f_0=0$. By \cref{lem:restrict-colors}, $f_i\ge ri/k$. By Hadamard's inequality and $\rho_{ij}\le S_i$,
\[
\frac12\log\det X+\log\delta
\le\log|\det(AZ)|
\le\sum_{i=1}^k(f_i-f_{i-1})\log S_i
\le\frac rk\sum_{i=1}^k\log S_i,
\]
where the last step is summation by parts with $\log S_{i+1}\ge\log S_i$. Hence $\Phi(X)\ge\frac1r\log\delta$, while $\Phi(I_r)\le\log(N_{\mathrm{ret}}\max_{i,j}\|z_{ij}\|)$, so $\Phi$ can drop by at most $\log\Lambda$.

\emph{Each update lowers $\Phi$ by at least $1/(16r)$.} Let $C=C(X)$, so $\tr C=1$, let $M=(rC)^{-1/2}$, and let $u_1,\ldots,u_r$ be the eigenvalues of $rC$, which sum to $r$. The new matrix is $(MA)^\top(MA)$, so the new $S_i$ is $S_i\mathbb E\|MY_i\|$ and the new determinant is $\det X/\det(rC)$. By Cauchy--Schwarz, concavity of $\log$, and $\frac1k\sum_i\mathbb E\|MY_i\|^2=\tr(M^2C)=1$,
\[
\Delta\Phi
=\frac1k\sum_i\log\mathbb E\|MY_i\|+\frac1{2r}\sum_\ell\log u_\ell
\le\frac1{2r}\sum_\ell\log u_\ell
=-\frac1{2r}\sum_\ell(u_\ell-1-\log u_\ell).
\]
Every summand is nonnegative, and when the test fails some $u_\ell<1/2$, whose summand exceeds $\log 2-1/2>1/8$. The $Y_i$ are independent and centred by construction.
\end{proof}

\begin{proof}[Proof of \cref{thm:intro-colorful}, first claim]
By \cref{lem:restrict-colors}, $k\ge(k_0/d)r\ge C_1r\log(2d)\ge2000\cdot2r\log(4r)$, using $r\le d$. So the balancing lemma (\cref{lem:balance}) applies to the family of \cref{lem:color-normalization} with $R=2r$, and step~3 needs at most two rounds in expectation. By the transfer lemma (\cref{lem:transfer}(ii) with $U=\{0\}$), $\sum_i a_iY_i=0$ gives $\sum_i(a_i/\rho_{iJ_i})z_{iJ_i}=0$, that is, $\sum_i(a_i\lambda_{iJ_i}/\rho_{iJ_i})x_{iJ_i}=0$ with positive coefficients, since the coordinates are an isometry of the retained span. Each rank evaluation, normalization update and run of \textsc{Balance} takes $\operatorname{poly}(N,d)$ operations, and \cref{lem:color-normalization} bounds the number of updates. Here $N$ is the original number of points and $\Lambda$ is defined for the retained family. The algorithm does not need to evaluate $\Lambda$.
\end{proof}

\begin{proof}[Proof of \cref{thm:intro-colorful}, second claim]
Apply the first claim to $\lceil C_1\log(2d)\rceil$ labelled copies of each class, which inherit the convex representations. There is at most one selected point per copy, hence at most $\lceil C_1\log(2d)\rceil$ points from any one original class. Carath\'eodory elimination~\cite{Caratheodory07} reduces the total support to at most $d+1$ points by removing points.
\end{proof}

The logarithm has a simple explanation for independent sampling. If every color consists of the vertices of the same simplex centred at the origin, then a successful sample must contain every vertex, and the coupon collector bound requires $\Omega(d\log(2d))$ independent uniform draws for a constant success probability.

\end{document}